\documentclass[11pt,a4paper]{article}
\usepackage{iftex}
\ifPDFTeX\pdfoutput=1\fi
\usepackage{jcappub}
\usepackage[T1]{fontenc}
\usepackage{booktabs}
\usepackage{placeins}
\newcommand{\Mpc}{\mathrm{Mpc}}
\newcommand{\LiFT}{\textsc{LiFT}}

\title{\fontsize{22}{25}\selectfont DESIgning the Multimodal Cosmos: constrained realization of CMB lensing, galaxy weak lensing, and kSZ from neural reconstruction of DESI DR1 LRGs}

\author[a,b,c,d]{Adrian E. Bayer,}
\author[c]{Daniel J. Eisenstein,}
\author[e,f]{and Liam Parker}

\affiliation[a]{The NSF AI Institute for Artificial Intelligence and Fundamental Interactions,\\
Cambridge, MA 02139, USA}
\affiliation[b]{Laboratory for Nuclear Science, Massachusetts Institute of Technology,\\
Cambridge, MA 02139, USA}
\affiliation[c]{Center for Astrophysics $|$ Harvard \& Smithsonian,
60 Garden Street,\\
Cambridge, MA 02138, USA}
\affiliation[d]{Perimeter Institute for Theoretical Physics,\\
31 Caroline Street North, Waterloo, Ontario N2L 2Y5, Canada}
\affiliation[e]{Department of Physics, University of California, Berkeley, \\
366 LeConte Hall MC 7300, Berkeley, CA 94720-7300, U.S.A}
\affiliation[f]{Physics Division, Lawrence Berkeley National Laboratory, \\
1 Cyclotron Road, Berkeley, CA 94720, USA}

\emailAdd{abayer@mit.edu}
\abstract{We present the first constrained realization of the Universe based on observations from the Dark Energy
Spectroscopic Instrument (DESI), using luminous red galaxies (LRGs) from Data Release~1 (DR1).
We run an N-body simulation to gravitationally evolve initial conditions inferred from these galaxies by the Linear Field Transformer (LiFT)---a neural, implicit field-level reconstruction method---to produce constrained matter density and velocity lightcones.
We predict cosmic microwave background
(CMB) lensing, galaxy shear, and velocity templates for the kinetic Sunyaev--Zel'dovich
(kSZ) effect. Cross-correlations detect the predicted matter distribution in Planck Public Release~4 (PR4) and Atacama Cosmology Telescope (ACT) Data Release~6 (DR6) CMB lensing with amplitude signal-to-noise ratios ($S/N$) $16.0$ and $19.3$, respectively. The predicted convergence achieves correlations of $r\simeq0.15$ and $0.27$ with these maps around $\ell=150$. Hyper Suprime-Cam (HSC) Year~3 galaxy shear provides complementary detection across source-redshift bins, with a combined $S/N$ of $28.1$, reaching correlations of $r\simeq0.26$--$0.28$ around $\ell=550$ in the two highest source bins. Velocity-weighted ACT temperature profiles give an $S/N$ of $10.44$ using 825{,}580 DESI galaxies. To our knowledge, these are the highest reported $S/N$ of CMB-lensing and kSZ cross-correlations, and the first galaxy-lensing cross-correlation, from a constrained realization of an external galaxy survey. 
We use HalfDome mocks to forecast the future sensitivity of Simons Observatory (SO) and the Legacy Survey of Space and Time (LSST).
These results connect neural reconstruction of DESI to dynamical predictions for
observed cosmic structure, providing a digital twin of our Universe, and a foundation for joint analyses of matter clustering, velocities, and baryonic physics.}
\begin{document}
\maketitle
\section{Introduction}
The cosmic web grew from small initial density fluctuations into the complex distribution of matter, galaxies, and gas observed today. Galaxy surveys map its luminous structures, while gravitational lensing probes the underlying matter distribution, and observations of cosmic gas reveal its thermal state. By reconstructing the initial density field and modelling its evolution, we can connect these observations and predict how the same structures appear across the multimodal sky.

The Dark Energy Spectroscopic Instrument (DESI) maps the three-dimensional galaxy distribution across a large cosmological volume, providing a starting point for reconstructing these initial conditions~\cite{DESIDR1}. By inferring cosmological initial conditions consistent with the observed galaxy distribution, we can construct a \emph{constrained realization}: a simulation tied to the structures in the observed Universe~\cite{HoffmanRibak1991}. A gravitational \emph{resimulation} evolves the reconstructed initial density field forward through cosmic time. It follows the formation of structures tied to the observed galaxies, predicting their surrounding dark matter distribution and coherent motions. With additional physical modelling, these predictions can extend to the distribution and thermal state of cosmic gas.
Together, this provides a digital twin of the observed Universe, connecting complementary observations through a common physical history. Combining galaxy, lensing, and gas measurements can constrain cosmology and astrophysics together, using their complementary sensitivities to probe structure growth and the physics linking galaxies, dark matter, and gas. Additionally, observations not used in the inference provide data-driven cross-validation tests of the model.

One route to reconstructing the initial density field is \textit{explicit field-level inference}, which optimizes~\cite{Seljak2017Optimal,Li2022pmwd,Modi2021CosmicRIM,Bayer2023Velocity,Bayer2026BAO,Dong2026Mujic} or samples~\cite{Schmidt2019EFT,Kostic2023EFT,Jasche2013,Bayer2023MCLMC,Doeser2024Emulator,Nguyen2024FieldLevel} a posterior defined by a gravitational forward model and a galaxy likelihood. The Bayesian Origin Reconstruction from Galaxies (BORG) approach has applied this framework to redshift surveys, including the Baryon Oscillation Spectroscopic Survey (BOSS) of the Sloan Digital Sky Survey (SDSS)~\cite{Jasche2013,Lavaux2019}. Manticore-Local uses this framework to construct a posterior ensemble of simulations of the nearby Universe from the 2M++ catalogue, connecting reconstructed structures to their observed positions, masses and motions~\cite{McAlpine2025Manticore}. Manticore-Deep extends the reconstruction to a larger volume and connects its density and velocity predictions to Planck cosmic microwave background (CMB) lensing and kinetic Sunyaev--Zel'dovich (kSZ) measurements~\cite{McAlpine2026}. The Exploring the Local Universe with reConstructed Initial Density field (ELUCID) project follows a complementary route, using the density distribution estimated from SDSS galaxy groups to infer initial conditions and construct high-resolution simulations of their cosmic environments~\cite{Wang2016ELUCID}.

Reconstructing DESI's volume while retaining small-scale structure requires inferring an increasingly large number of initial-density modes and following their nonlinear evolution. Efficient inference and accurate recovery of these modes are therefore central to realizing DESI's potential. Ongoing efforts include ELUCID-DESI, which has developed an initial-condition solver for a planned Bright Galaxy Survey (BGS) reconstruction and demonstrated recovery of density, tidal and velocity fields in DESI-like mocks~\cite{Hong2026ELUCID,Li2026ELUCID}.
Extending such approaches to smaller scales also places greater demands on the assumed galaxy-bias, systematics, and likelihood models, whose accuracy can limit how much of the available information is recovered.

Neural reconstruction---or \textit{implicit field-level inference}---learns the inverse relation from simulations using machine learning~\cite{Shallue2023CNN,Chen2023CNN,Legin2024,CuestaLazaro2024Interpolants,Parker2025Subgrid,Doeser2026Reliability,Bayer2026BAO,Parker2026}, removing the reliance on a tractable analytic likelihood. Applications include improved initial-field recovery in galaxy mocks~\cite{Parker2025Subgrid,Bayer2026BAO} and direct reconstruction of density and velocity fields from the Two Micron All Sky Survey (2MASS) Redshift Survey, using separately trained networks for the two fields~\cite{Lilow2024}.

In DESI-like mocks, neural reconstruction has been shown to recover small-scale initial-density modes more accurately than explicit field-level reconstruction~\cite{Bayer2026BAO}. This approach has recently been applied to luminous red galaxy (LRG) data from DESI Data Release~1 (DR1), using a transformer architecture to reconstruct the initial field while accounting for the survey geometry and selection~\cite{Parker2026}---the Linear Field Transformer (\LiFT). Although \LiFT\ was initially developed for baryon acoustic oscillation (BAO) measurements, its reconstructed field can also initialize cosmological resimulations.

The overlap of DESI with lensing and CMB observations makes these predictions directly relevant to the observed sky. CMB lensing and galaxy weak lensing probe the projected matter distribution with complementary redshift sensitivity, while the kSZ effect probes electron-weighted line-of-sight velocities. Existing DESI cross-correlation measurements demonstrate the information available in these connections: galaxy clustering combined with Planck and Atacama Cosmology Telescope (ACT) CMB lensing constrains growth and galaxy bias~\cite{Maus2025DESILensing,Sailer2025DESILensing}, and velocity-weighted ACT temperatures constrain ionized gas around DESI galaxies~\cite{RiedGuachalla2025LRG,Qu2026LRG}. These observables could eventually enter a shared reconstruction: joint density--velocity inference in mocks demonstrates the additional information available from velocities~\cite{Bayer2023Velocity}, while Bayesian analyses of observed kSZ signals show how uncertainty in reconstructed velocities can be propagated into signal constraints~\cite{Nguyen2020KSZ}.

Here we present the first constrained realization based on DESI observations, using DR1 LRGs over $0.4<z<1.1$. We evolve the reconstructed initial field into matter and velocity lightcones, and use them to predict the gravitational lensing and coherent motions associated with the structures traced by DESI. We measure their cross-correlations with Planck Public Release~4 (PR4) and ACT Data Release~6 (DR6) CMB lensing, Hyper Suprime-Cam (HSC) Year~3 (Y3) galaxy shear, as well as ACT velocity-weighted CMB temperatures. We quantify both the detection of the predicted structures and their agreement with the observed fields across angular scales and source redshifts. Direct galaxy projection and projected Wiener filtering provide complementary baselines for the lensing predictions. We additionally use HalfDome~\cite{Bayer2024} and AbacusSummit \cite{Maksimova2021AbacusSummit} mocks to establish the accuracy of our predictions and separate reconstruction errors from the effects of unreconstructed line-of-sight matter and noise. Finally, we forecast how well lensing observations from the Simons Observatory (SO) and the Legacy Survey of Space and Time (LSST) could detect correlations with DESI constrained realizations.

The paper is organized as follows. Section~\ref{sec:methods} describes the data, reconstruction, forward evolution, and comparison methods. Section~\ref{sec:mock-results} validates the predictions against simulation truth. Sections~\ref{sec:cmb-observations} and~\ref{sec:galaxy-main} present CMB- and galaxy-lensing observations, interpret them using the mocks, and forecast sensitivity for future survey data. Section~\ref{sec:velocity-main} examines the velocity predictions and their correlations with CMB temperature. Section~\ref{sec:conclusions} discusses the implications and conclusions. The appendices give covariance calculations and validation checks.

\section{Methods}
\label{sec:methods}
In this section, we introduce the data and reconstruction (\S\ref{sec:data-reconstruction}), the mock catalogues (\S\ref{sec:validation-geometry}), and the forward model (\S\ref{sec:forward-modeling}). We then describe the direct-galaxy and projected Wiener filter baselines (\S\ref{sec:projected-baselines}) and define the comparison statistics (\S\ref{sec:comparison-metrics}).

\begin{figure}[!tbp]\centering
\includegraphics[width=\textwidth]{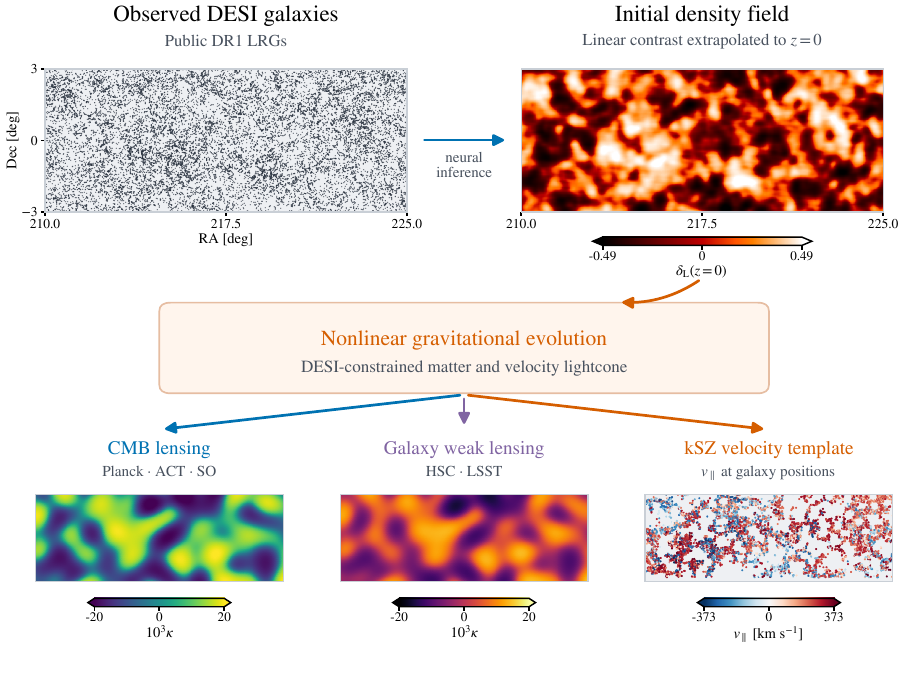}
\caption{\textbf{From DESI galaxies to lensing and velocity predictions.} The top panels show DR1 LRGs and the reconstructed linear density in the Galaxy And Mass Assembly 15-hour field (GAMA15), at $210^\circ\leq\mathrm{RA}<225^\circ$ and $-3^\circ\leq\mathrm{Dec}<3^\circ$. Coordinates are right ascension (RA) and declination (Dec) in the International Celestial Reference System (ICRS). Illustrated galaxies have $0.6\leq z<0.8$. The initial density illustration is the average across this comoving-distance interval and extrapolated to $z=0$. Nonlinear evolution predicts CMB and galaxy-lensing convergence and radial velocities at matched galaxy positions. Lensing includes the full reconstructed interval, filtered to $40\leq\ell\leq200$; galaxy lensing shows the highest-redshift HSC source bin. The initial-density illustration includes sightlines with incomplete reconstruction coverage; lensing panels apply the reconstruction mask. The kSZ branch shows matter velocities smoothed at $15\,h^{-1}\Mpc$. Note that this is an illustration of the GAMA15 patch: for the main analysis we use the full DESI DR1 LRG redshift range and available reconstruction coverage.}
\label{fig:desi-concept}
\end{figure}

Figure~\ref{fig:desi-concept} illustrates how the reconstructed field becomes lensing and velocity predictions.

\subsection{Data and reconstruction}
\label{sec:data-reconstruction}
We use DESI DR1 LRGs at $0.4<z<1.1$. Projected galaxy measurements use the public v1.2 catalogue with positive catalogue weights, four random catalogues per cap and no Feldman--Kaiser--Peacock (FKP) weighting. The galaxy catalogue is used as input to the initial condition reconstruction algorithm. We also use the galaxy catalogue directly to predict lensing through projection and Wiener filtering, described in Section \ref{sec:projected-baselines}. 

The initial density is reconstructed with \LiFT{}~\cite{Parker2026}. The method builds on earlier convolutional neural network reconstruction~\cite{Parker2025Subgrid}, which was shown to improve initial-field recovery compared to both perturbation-based and explicit field-level approaches in DESI-like mocks~\cite{Bayer2026BAO}. \LiFT{} accounts for survey geometry and selection and was validated on independent HalfDome and AbacusSummit mocks.
 \LiFT{} is a three-dimensional transformer that uses the galaxy density field and standard BAO reconstruction as input, together with position, redshift, and coverage information. It learns corrections to the BAO reconstruction to predict the initial linear field from simulated lightcones with varied halo occupation and survey selection. Its output, $\widehat\delta_{\rm lin}(\boldsymbol x)$, is the dimensionless, observer-centred real-space linear matter contrast extrapolated to $z=0$. It uses a mean-squared-error objective, thus the prediction approximates the field-level posterior mean. We evolve this deterministic estimate to predict lensing and velocities and compare them with independent observations using the statistics in Appendix~\ref{sec:lensing-statistics}.

The external lensing measurements are the Planck PR4 minimum-variance map reconstructed from NPIPE maps with the Planck 2018 lensing pipeline (the ``2018-like'' PR4 map, rather than the baseline generalized-minimum-variance map)~\cite{Carron2022,PlanckNPIPE2020}, the ACT DR6 baseline minimum-variance map~\cite{Madhavacheril2023,Qu2023}, and the HSC Y3 shear catalogue~\cite{Li2022HSCShear}. HSC uses four photometric-redshift selections spanning $0.3<z_{\rm phot}<1.5$ and their released source distributions~\cite{Dalal2023,Rau2023}. Appendix~\ref{sec:cmb-release-checks} describes the CMB-lensing release simulations. Appendix~\ref{sec:galaxy-support} details the HSC catalogue calibration, shear analysis and validation checks. Table~\ref{tab:wl-areas} gives the DESI catalogue overlaps, including those for the SO and LSST forecast windows.
\begin{table}[!htbp]
\centering
\begin{tabular}{lrr}
\toprule
Dataset & $A_{\rm cat}$ [$\mathrm{deg}^2$] & $A_{\rm eff}$ [$\mathrm{deg}^2$] \\
\midrule
Planck PR4 & 5{,}405.1 & 4{,}798.7 \\
ACT DR6 & 2{,}100.3 & 1{,}880.9 \\
SO & 4{,}158.6 & 3{,}740.2 \\
HSC bin 1 & 368.8 & 179.6 \\
HSC bin 2 & 369.2 & 218.6 \\
HSC bin 3 & 369.1 & 232.4 \\
HSC bin 4 & 368.3 & 219.5 \\
LSST & 3{,}037.2 & 2{,}862.6 \\
\bottomrule
\end{tabular}
\caption{\textbf{DESI survey overlaps.} $A_{\rm cat}$ is the catalogue overlap area estimated from random counts. $A_{\rm eff}$ accounts for the nonuniform analysis weights, including survey windows and HSC source weights. Appendix~\ref{sec:support-robustness} gives the mathematical definitions.}
\label{tab:wl-areas}
\end{table}

For the temperature comparison, we use the joint ACT+Planck DR6.02 needlet internal linear combination (NILC) maps, including alternatives with the thermal Sunyaev--Zel'dovich (tSZ) foreground deprojected~\cite{Coulton2024}.\footnote{\label{fn:act-nilc-release}\href{https://lambda.gsfc.nasa.gov/product/act/act_dr6.02/act_dr6.02_nilc_info.html}{ACT DR6.02 NILC release documentation}.}
Appendix~\ref{sec:velocity-ksz-development} gives the velocity construction and temperature-correlation methods.

For DESI and mock predictions, we trilinearly interpolate the binary three-dimensional reconstruction mask~\cite{Parker2026} and multiply the predicted density contrast by the resulting fractional mask weights before radial projection. %Observed lensing includes the full line-of-sight signal.
For observed lensing comparisons and forecasts, we derive angular weights from the public DESI DR1 LRG random catalogues, intersected with each external survey's valid footprint. The random density estimates fractional angular coverage. The resulting survey windows are applied identically to observations and to DESI and mock predictions within each comparison, while each prediction retains its own radial mask weights. CMB windows also include angular boundary apodization. Appendix~\ref{sec:support-robustness} gives the full window and projection prescription.

\subsection{Mock catalogues}
\label{sec:validation-geometry}
We use eleven HalfDome realizations~\cite{Bayer2024}\footnote{\url{https://halfdomesims.github.io/}.}, each with distinct initial phases.
The HalfDome lightcone includes the DESI LRG redshift range, and provides true lensing and velocity targets, and DESI LRGs \cite{Parker2026} for validation.
HalfDome and our resimulations both use FastPM, and these were the mock family used to train \LiFT.
To test against matter fields generated with a different gravity solver, we use AbacusSummit DR1 LRG mocks, with realistic ALTMTL catalogues, which model DESI tile ordering, target priorities and fibre collisions, and thinned catalogues, constructed by subsampling complete catalogues using a tile-replay completeness model~\cite{Maksimova2021AbacusSummit,Parker2026} in Appendix~\ref{sec:abacus-robustness}.

\subsection{Forward modeling}
\label{sec:forward-modeling}
\subsubsection{N-body simulation}
\label{sec:forward-evolution}
We evolve the DESI and mock reconstructed initial fields with FastPM~\cite{Feng2016,Bayer2021FastPM}, following the HalfDome simulation approach~\cite{Bayer2024}, with the simulation specification defined in Table~\ref{tab:simulation-setup}. A comparison with using Abacus \cite{Garrison2021Abacus} as the forward model supports the adopted FastPM settings for our analysis, and is documented in Appendix~\ref{sec:abacus-forward-model}.

We use a single $5{,}333.33\,h^{-1}\Mpc$ box to contain the DESI North Galactic Cap (NGC) and South Galactic Cap (SGC) and evolve both regions within a common volume.
We evolve the reconstructed initial field without adding random small-scale noise. We tested adding small-scale modes using the prior beyond the supplied Fourier band and a mock-calibrated residual spectrum within it. Averaging the evolved maps did not yield a clear improvement in these tests.
The resimulation lightcone output records shell mass and radial momentum in 400 radial shells at $N_{\rm side}=2{,}048$. We multiply the density contrast by the interpolated reconstruction mask before averaging onto a 100-shell, $N_{\rm side}=1{,}024$ grid for analysis. The source kernels and HalfDome truth retain their original 100-shell resolution.

We adopt $(\Omega_m,h)=(0.3152,0.6736)$ for the DESI resimulation, matching the Planck 2018-based baseline cosmology of the DESI AbacusSummit mocks, and $(0.3089,0.6774)$ for HalfDome, matching its simulation cosmology (also close to the flat $\Lambda$CDM best fit from DESI DR1+CMB+Pantheon+ [$(\Omega_m,h)=(0.30891,0.67811)$])~\cite{DESI2024FullShapeCosmology}. We tested both cosmologies on DESI and one HalfDome mock and found that nonlinear CMB- and galaxy-lensing correlations change by $|\Delta r|<0.002$, power by less than $1.5\%$, and that rebuilding the mock reference leaves the fitted correlation amplitudes $A$ unchanged.

To isolate the contribution of nonlinear evolution in the mock comparisons, we additionally construct a linear reference from the same initial fields, retaining the same input modes and reconstruction mask.
For the linear reference, we scale the reconstruction by the linear growth factor $D(z)$, such that $\delta_{\rm linear}(\boldsymbol x,z) =\frac{D(z)}{D(0)}\widehat\delta_{\rm lin}(\boldsymbol x)$.
We evaluate this reference directly along the observer's past lightcone, applying the growth factor at each sampled redshift. Spatial sampling uses cubic interpolation of the reconstructed grid.

\begin{table}[tb]
\centering
\begin{tabular}{lc}
\toprule
Setting & Value \\
\midrule
Box side [$h^{-1}\Mpc$] & $5{,}333.33$ \\
Initial condition grid & $1{,}024^3$ \\
Particles & $2{,}048^3$ \\
Force mesh & $4{,}096^3$ \\
Lagrangian perturbation theory (LPT) mesh & $1{,}024^3$ \\
Starting redshift & $9$ \\
Final redshift & $0.4$ \\
Time nodes (intervals) & $42\ (41)$ \\
\bottomrule
\end{tabular}
\caption{Resimulation settings.}
\label{tab:simulation-setup}
\end{table}

%Particle, force and angular resolution checks on the fiducial mock support the stability of the combined lensing sensitivities, with absolute power more sensitive to numerical settings. These checks do not establish convergence for every HSC source bin, kSZ or the larger DESI volume.

\subsubsection{Lensing modeling}
We convert the mass shells to density contrasts relative to the cosmological mean. We project these density contrasts with the line-of-sight weights appropriate to CMB or galaxy lensing. We construct convergence in the Born approximation, integrating density along unperturbed directions, following ~\cite{Tokiwa2026}. A matched test on one mock, using lens planes at $z<4$, showed that replacing Born projection with multiple-plane ray tracing changed the reconstruction--truth correlation coefficient by less than $3\times10^{-4}$ over the tested scales up to $\ell=1000$. For a source distribution normalized in comoving distance,
\begin{equation}
 \kappa(\hat{\boldsymbol n})=\int d\chi\,W_\kappa(\chi)\,
 \delta(\chi\hat{\boldsymbol n},z),
 \label{eq:lensing-kernel}
\end{equation}
where the lensing kernel is
\begin{equation*}
 W_\kappa(\chi)=\frac{3\Omega_m H_0^2}{2c^2}\frac{\chi}{a}
 \int_\chi^\infty d\chi_s\,n(\chi_s)\frac{\chi_s-\chi}{\chi_s}.
\end{equation*}
Here $\chi$ is comoving distance, $a=(1+z)^{-1}$, and $n(\chi_s)d\chi_s=n(z_s)dz_s$. CMB lensing uses a single source at $z_\star=1{,}100$; galaxy lensing uses each sample's normalized source-redshift distribution. We apply the lensing kernel to the mask-weighted shell density contrasts and sum along the line of sight. The predictions contain only the reconstructed radial interval and spatial coverage; full-depth targets also contain unreconstructed foreground and background matter.

For the observed galaxy-lensing comparison and matched mock forecasts, we convert predicted convergence to shear before applying the catalogue window. Predictions and calibrated observations undergo the same weighted spin analysis, yielding convergence-equivalent E-mode fields while retaining mask-induced mode coupling and E/B mixing (appendix~\ref{sec:galaxy-calibration}).

\subsubsection{Velocity modeling}
\label{sec:aperture-temperatures}

The kSZ temperature shift traces electron-weighted line-of-sight motion. We test the predicted velocities using compensated aperture photometry (CAP)~\cite{Schaan2021CAP}, which measures the CMB temperature difference between a disk and its surrounding equal-area annulus. Following \cite{RiedGuachalla2025LRG}, we weight these measurements by the predicted velocities to enable direct comparison with their continuity-equation-based DESI DR1 kSZ result.

For map $p$ and velocity model $m$, the velocity-weighted temperature signal at aperture radius $\alpha$ is
\begin{equation}
 T^{\rm CAP}_{mp}(\alpha)=-\frac{\sum_i w_i (u_{mi}-\bar u_{w,m})\Theta_{ip}(\alpha)}{W\sigma_{u,m}},
 \label{eq:observed-velocity-cap-draft}
\end{equation}
where $\Theta_{ip}(\alpha)$ is the temperature difference at galaxy $i$, $w_i=1$ for the primary kSZ measurement, $W=\sum_iw_i$ and $u_{mi}=v_{\parallel,mi}/c$ is positive for motion away from the observer. We subtract the weighted mean velocity, $\bar u_{w,m}=\sum_iw_i u_{mi}/W$, and normalize by the weighted standard deviation,
\begin{equation*}
 \sigma_{u,m}^2=\frac{\sum_iw_i(u_{mi}-\bar u_{w,m})^2}{W}.
\end{equation*}
The minus sign makes the expected kSZ signal positive. Dividing by the template's velocity standard deviation removes its overall amplitude, leaving $T^{\rm CAP}$ in $\mu\mathrm K$. This normalization leaves the velocity calibration and gas optical depth unspecified.
We construct the radial-velocity template by smoothing the resimulation's mass and radial momentum separately over a scale $R=15\,h^{-1}\Mpc$ and then taking their ratio. The smoothing uses radial and angular filters on the lightcone shells.

{\emergencystretch=1em
Appendix~\ref{sec:native-shell-velocity} specifies the finite-shell velocity filter and the linear reference for mock validation; Appendix~\ref{sec:r20-observed-temperature} gives the catalogue, maps, filters, and apertures; Appendix~\ref{sec:temperature-covariance} defines the profile fit and bootstrap covariance.\par}

\subsection{Direct galaxy projection and Wiener filtering}
\label{sec:projected-baselines}
As a baseline, we directly correlate the projected DESI galaxy field with lensing. We weight galaxy and random counts by the lensing kernel divided by the redshift-selection function, retaining the catalogue weights. Random counts are normalized separately in each cap and redshift slice before subtraction. We report only $r$, since the overall normalization is arbitrary.

As another baseline, we also predict lensing from the projected galaxy density using Wiener filtering~\cite{Zaroubi1995Wiener}. This combines the galaxy measurements with a model for matter clustering and galaxy-count noise. Well-measured modes are determined mainly by the data, while noisy modes are suppressed towards the prior mean. For galaxy measurements $\boldsymbol d=R\boldsymbol\delta+\boldsymbol n$, the estimate is
\begin{equation}
 \widehat{\boldsymbol\delta}_{\rm W}
 =S R^{\mathsf T}(R S R^{\mathsf T}+N)^{-1}\boldsymbol d,
 \label{eq:projected-wiener}
\end{equation}
where $\boldsymbol\delta$ is the projected matter contrast, $R$ includes galaxy bias and survey response, and $S$ and $N$ are the matter and count-noise covariances. This is the conditional mean under the Gaussian model and the minimum-mean-square-error linear prediction for the adopted covariances. The broad lensing kernels and sparse LRG sampling make it a well-motivated benchmark for these measurements.

We divide the galaxies into four redshift slices with edges $z=(0.4,0.6,0.8,0.95,1.1)$, subtract the expected counts using the random catalogues, and fit a mean separately in each cap and slice. We assume a linear galaxy bias $b=2$ and a Gaussian projected-matter prior with power given by HALOFIT at the HalfDome cosmology~\cite{Takahashi2012}, treating the slices as independent. The count-noise model follows the survey selection inferred from the random catalogues and is normalized using the squared galaxy weights. We combine the inferred matter in these slices with the appropriate lensing kernels, applying the same shear conversion as for the resimulation. The filter uses no observed lensing information.

The comparisons use the same lensing targets, angular windows and multipole bands, and account for shared observational noise. Across eight mocks, replacing HALOFIT with HMcode2020, varying the prior-power amplitude by $\pm20\%$, or changing the galaxy bias from $b=2$ to $1.6$ or $2.4$ changes the noise-averaged ensemble-mean correlation by $|\Delta r|<0.002$ in every retained band. The corresponding power transfer $T$ changes by up to $34\%$.

To investigate the complementarity of the resimulation and Wiener predictions, we also form a hybrid prediction. For each multipole band $b$, their harmonics are combined after applying the analysis window and, for observed galaxy lensing, the shear operator:
\begin{equation}
 p^{\rm hyb}_{\ell m}
 =w_{{\rm R},b}p^{\rm R}_{\ell m}
 +w_{{\rm W},b}p^{\rm W}_{\ell m},
 \qquad \boldsymbol w_b=\boldsymbol P_b^{-1}\boldsymbol c_b .
 \label{eq:hybrid-prediction}
\end{equation}
Here $p^{\rm R}_{\ell m}$ and $p^{\rm W}_{\ell m}$ are the spherical-harmonic coefficients of the resimulation and projected Wiener predictions. The real weights $w$ are constant within each multipole band. The matrix $\boldsymbol P_b$ contains their auto-bandpowers on the diagonal and mutual cross-bandpower off the diagonal; $\boldsymbol c_b$ contains their cross-bandpowers with the corresponding noiseless mock target, using the same angular processing. We average $\boldsymbol P_b$ and $\boldsymbol c_b$ over the calibration mocks before solving for the weights. This minimizes the mean squared residual on those mocks. Each target and analysis window is calibrated separately.
Each mock is evaluated with weights fitted to the other ten mocks; the reported means average the eleven held-out values of $r$. Observed predictions use weights fitted to all eleven mocks, without using observed lensing in the fit. This calibration fits only the combination weights; the underlying reconstructions are unchanged. The weights are not constrained to sum to unity. We report the hybrid correlation $r$, which is unchanged by an overall positive rescaling of the prediction.

\subsection{Comparison statistics}
\label{sec:comparison-metrics}
For prediction $p$ and target $t$, the correlation coefficient measures their spatial agreement:
\begin{equation}
 r=\frac{C^{pt}}{\sqrt{C^{pp}C^{tt}}},
 \label{eq:common-metrics}
\end{equation}
where $C^{pt}$ is their windowed cross-bandpower, and $C^{pp}$ and $C^{tt}$ are the corresponding auto-bandpowers. Their transfer function is defined by
\begin{equation*}
 T=\frac{C^{pp}}{C^{tt}}.
\end{equation*}
We retain measurement noise in the observed target auto-power and do not rescale $T$. Thus $T=1$ is not generally expected when comparing a prediction over the reconstructed redshift interval with a full-depth or noisy target.

All predictions within a comparison use the same angular window and processing. We use $20\leq\ell\leq1{,}000$, with lower cuts of $\ell=40$ for ACT and $\ell=300$ for HSC; LSST forecasts use the full range. Appendix~\ref{sec:angular-operator} specifies the bandpowers and map processing, and Appendix~\ref{sec:support-robustness} gives the angular windows.

The mock-truth references in Figure~\ref{fig:mock-accuracy} compare known matter within the reconstructed volume with each panel's target, using matched radial weights, kernels and angular processing. The approximate galaxy sampling noise reference predicts how sparse LRG sampling reduces the correlation $r$. For each mock, we estimate the scale-dependent relation between galaxies and matter using the other ten mocks. We combine this relation with the Poisson noise expected from the weighted galaxy and random catalogues, applying the same survey windows and map processing as in the measurements. The random-catalogue contribution accounts for its finite sampling of the survey selection. All references are averaged over the eleven skies.

For the mock curves shown alongside observations, we add Planck/ACT CMB-lensing reconstruction noise or HSC galaxy shape noise to the target maps before calculating the correlations and power ratios.

For observed lensing, we fit the raw cross-bandpowers to a fixed reference profile averaged over the HalfDome mocks, with amplitude $A$: $A=1$ reproduces the reference, and $A=0$ denotes zero correlation. The fit retains cross-band covariance. We report the signal-to-noise ratio, $S/N=\widehat A/\sigma_A$, with uncertainty from chance alignments between a fixed prediction and an independent full-depth lensing sky, including measurement noise. The detection $S/N$ changes little when we vary the mocks used to construct the reference profile (Appendix~\ref{sec:reference-validation}). Forecast sensitivities use the adopted signal and noise model. Figure errors instead vary measurement noise with predictions and measured normalization fixed. Appendix~\ref{sec:lensing-statistics} gives the reference profiles, covariances, and uncertainty conventions.

Hybrid correlation errors propagate the joint cross-bandpower covariance, retaining shared measurement noise between predictions and bands, at fixed predictions and measured target normalization. They do not include uncertainty in the fitted combination weights.

\section{Mock resimulations}
\label{sec:mock-results}
In this section, we validate the matter, lensing, and velocity predictions against HalfDome truth.

\begin{figure}[p]\centering
\includegraphics[width=.98\textwidth,height=.79\textheight,keepaspectratio]{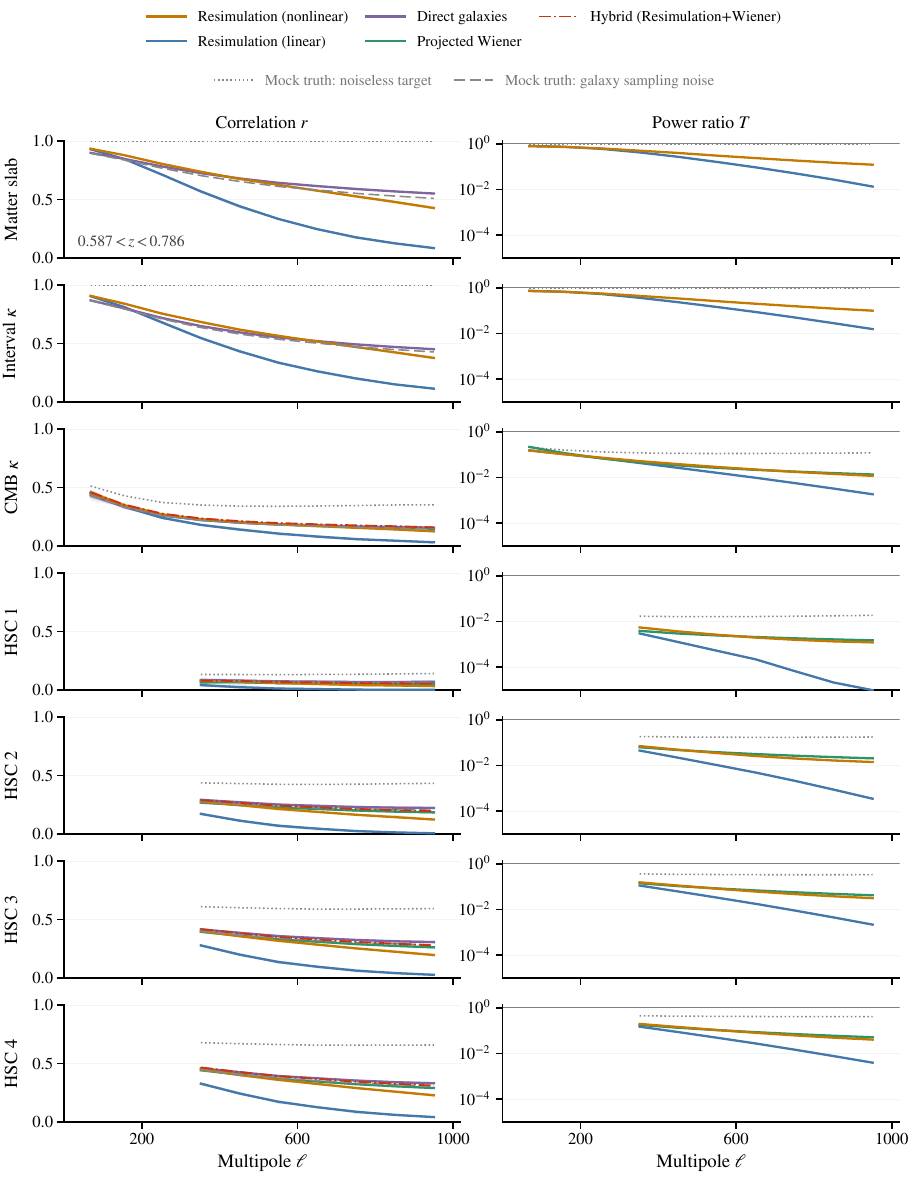}
\caption{\textbf{Mock validation of matter and lensing predictions.} Columns show $r$ and $T$. Rows show a thin matter slab, reconstructed-interval convergence, full-depth CMB convergence, and HSC bins~1--4. Coloured lines show eleven-mock means for the resimulation, linear reference, direct galaxy projection, projected Wiener filtering, and the resimulation--Wiener hybrid. Wiener-based results are shown only for full-depth lensing; direct galaxies only in $r$. Targets are noiseless. The first three rows use ten bands over $20\leq\ell\leq1{,}000$; HSC uses seven over $300\leq\ell\leq1{,}000$, released Y3 source distributions (appendix~\ref{sec:galaxy-calibration}), foreground through $z=4$, and each reconstruction's mask as a scalar-convergence window. Grey dotted curves compare reconstructed-volume mock matter with each target. Grey long-dashed $r$ curves show approximate galaxy sampling noise, including galaxy and finite-random Poisson noise.}
\label{fig:mock-accuracy}\label{fig:matter-accuracy}\label{fig:wl-r}
\end{figure}

Figure~\ref{fig:mock-accuracy} shows the correlation and power ratio of the matter and lensing predictions. The resimulation recovers matter structure and its lensing contribution within the reconstructed volume. 
The matter and lensing targets in this section are noiseless simulation fields. Both CMB and galaxy lensing are analysed as scalar convergence over each mock's reconstruction footprint; the galaxy-lensing cases use the four HSC source distributions and include foreground through $z=4$. The survey comparisons in Sections~\ref{sec:cmb-observations} and~\ref{sec:galaxy-main} use the observed footprints and include CMB-lensing reconstruction noise and galaxy shape noise, respectively. For HSC, these comparisons also apply the catalogue-weighted shear analysis. The lowest source bin has weak correlation because little of its lensing kernel overlaps the reconstructed matter; higher bins give that matter more weight and correlate more strongly.

Compared with linear evolution of the same initial fields, the resimulation improves matter and lensing correlations. The gain is clearer towards smaller scales in galaxy lensing, whose lower-redshift kernels probe smaller physical scales than CMB lensing at a fixed angular multipole.

We also compare correlations with the projected galaxy field and with projected Wiener predictions for full-depth lensing. For matter, the lensing kernel is replaced by the slab's radial weight. Wiener filtering gives higher correlations towards the highest multipoles.

The resimulation--Wiener hybrid improves the mean correlation over either constituent prediction, indicating complementary recovery of signal. At $500\leq\ell\leq599$, HSC bins~3 and~4 reach $r=0.352$ and $0.393$, compared with $0.320$ and $0.362$ for the resimulation and $0.331$ and $0.371$ for Wiener.

The noiseless mock-truth reference compares matter within the reconstructed volume, matching both the LRG redshift range and the reconstruction's angular mask, with the same slab or interval in the first two rows and full-depth lensing in the remaining rows. Its departure from unity for full-depth lensing shows the effect of incomplete coverage. The approximate galaxy sampling noise reference indicates that sparse sampling can account for much of the correlation reduction. Scatter in the galaxy--matter relation and reconstruction limitations can also contribute.

We also compare projected matter slabs from AbacusSummit with HalfDome in Appendix~\ref{sec:abacus-robustness}, comparing the realistic ALTMTL and thinned catalogues. Projected correlations and nonlinear gains are broadly similar to HalfDome. The realistic ALTMTL catalogue gives slightly lower high-multipole correlation and gain relative to the thinned catalogue. Appendix~\ref{sec:abacus-forward-model} performs a separate test where we replace the FastPM forward model with an Abacus forward model using the same initial fields. Abacus produces more small-scale power but generally similar lensing correlations to FastPM and velocity predictions, supporting the adopted FastPM settings for our present analysis.

\begin{figure}[tbp]\centering
\includegraphics[width=.75\textwidth]{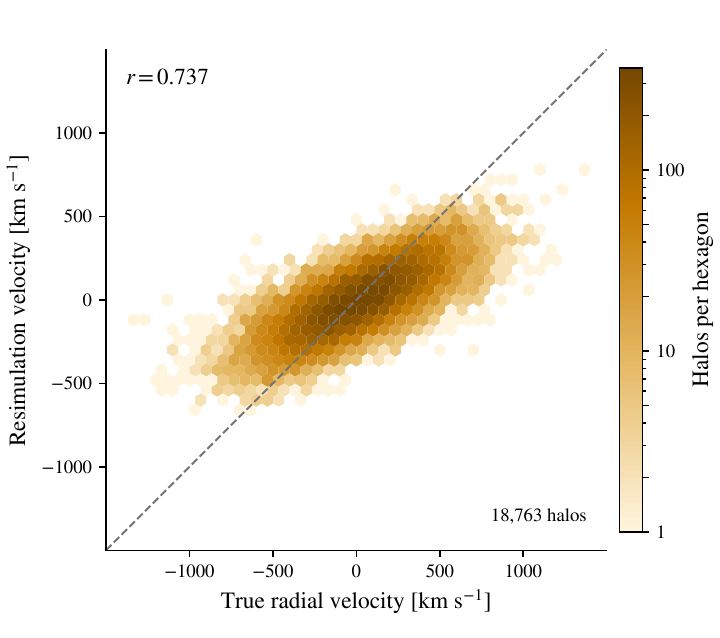}
\caption{\textbf{Mock validation of radial velocities.} We compare resimulation predictions with true halo bulk velocities for all 18{,}763 selected halos in the fiducial mock. Hexagons show the number of halos on a logarithmic colour scale. Predictions use $15\,h^{-1}\Mpc$ radial and angular smoothing. The resimulation correlation is $0.737$. This is a single-sky, geometry-selected sample, without matching to the observed LRG or cluster populations.}
\label{fig:mock-velocity-scatter}
\end{figure}

The reconstructed field also predicts coherent motions. Figure~\ref{fig:mock-velocity-scatter} compares the resimulation prediction with halo truth across the full selected halo sample of the fiducial realization. These tests use geometry-selected halo samples with no additional halo-mass cut, without matching to the observed LRG or cluster selection. We smooth the predicted matter velocity radially and angularly at $R=15\,h^{-1}\Mpc$, evaluate it at the original halos' real-space positions, and compare it with their bulk radial velocities. The mean correlation across the mocks is $r=0.73$, with similar results for linear velocities.

\section{CMB lensing}
\label{sec:cmb-observations}
In this section, we compare the DESI lensing predictions with Planck and ACT (\S\ref{sec:cmb-observed-comparison}). We then forecast the sensitivity of SO (\S\ref{sec:cmb-forecasts}).

\subsection{Comparing DESI predictions with observed CMB lensing}
\label{sec:cmb-observed-comparison}
\begin{figure}[tbp]\centering
\includegraphics[width=\textwidth,height=.85\textheight,keepaspectratio]{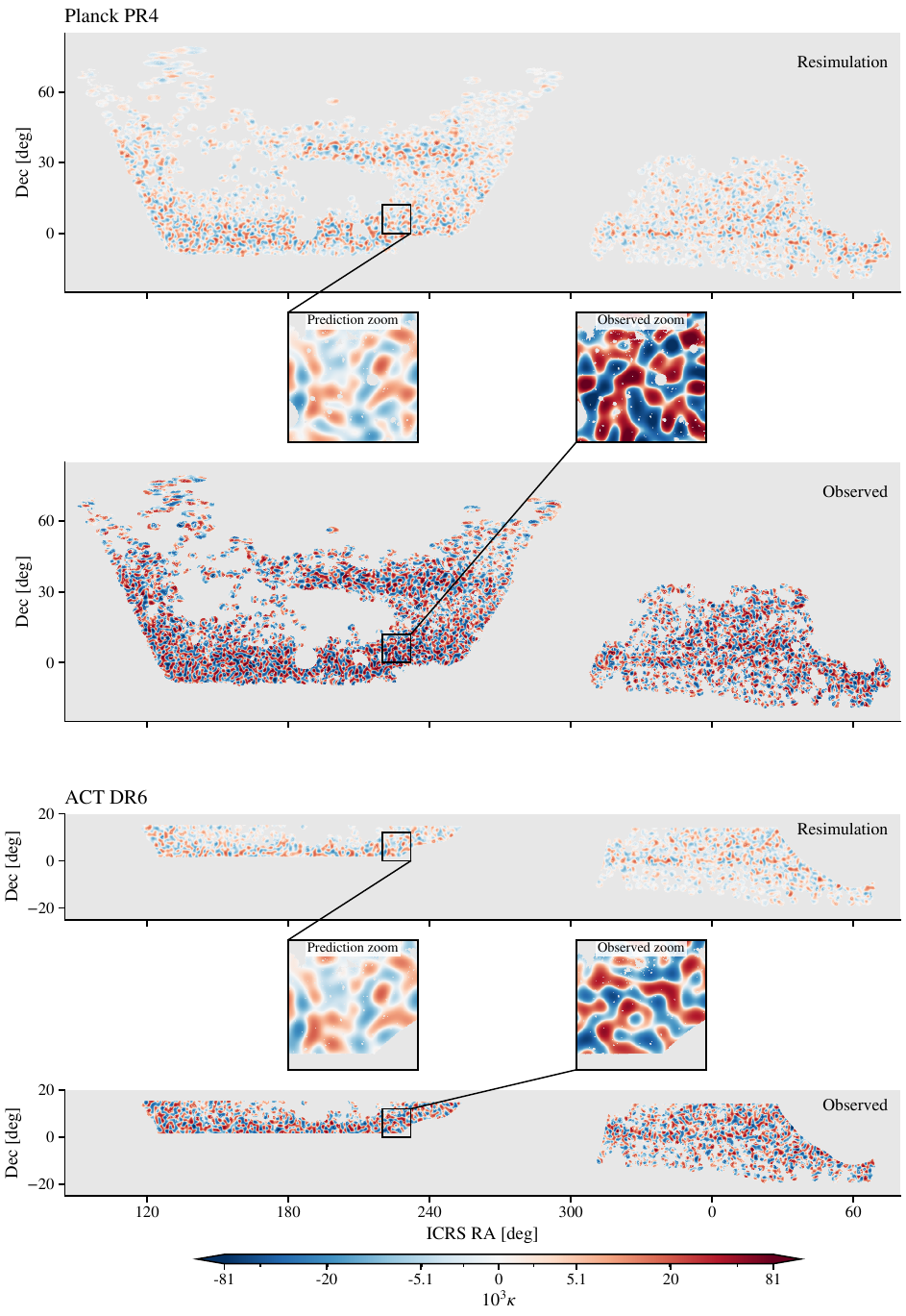}
\caption{\textbf{DESI resimulation predictions compared with observed CMB convergence.} Upper and lower groups show Planck PR4 and ACT DR6, respectively, after survey masking. The maps use the primary random-weighted angular footprints. Predictions contain only the reconstructed radial and spatial contribution, while observations include full-depth lensing and reconstruction noise. All panels use $40\leq\ell\leq200$ and a common colour scale. Black squares and connectors identify matching zooms of the same $12^\circ\times12^\circ$ patch to assess visual correspondence. Grey pixels lie outside the survey windows. Table~\ref{tab:wl-areas} gives the catalogue overlaps and effective areas.
%All maps use $40\leq\ell\leq200$ and one physical asinh colour scale (transition 0.00407; saturation beyond $\pm0.0814$ in dimensionless convergence), without independent normalization or a second window multiplication. The spectral analysis extends to $\ell=1000$.
}
\label{fig:desi-cmb-maps}
\end{figure}

Figure~\ref{fig:desi-cmb-maps} compares the DESI DR1 resimulation with Planck PR4 and ACT DR6. The zoomed panels show features shared by the predicted and observed maps.

\begin{figure}[tbp]\centering
\includegraphics[width=\textwidth]{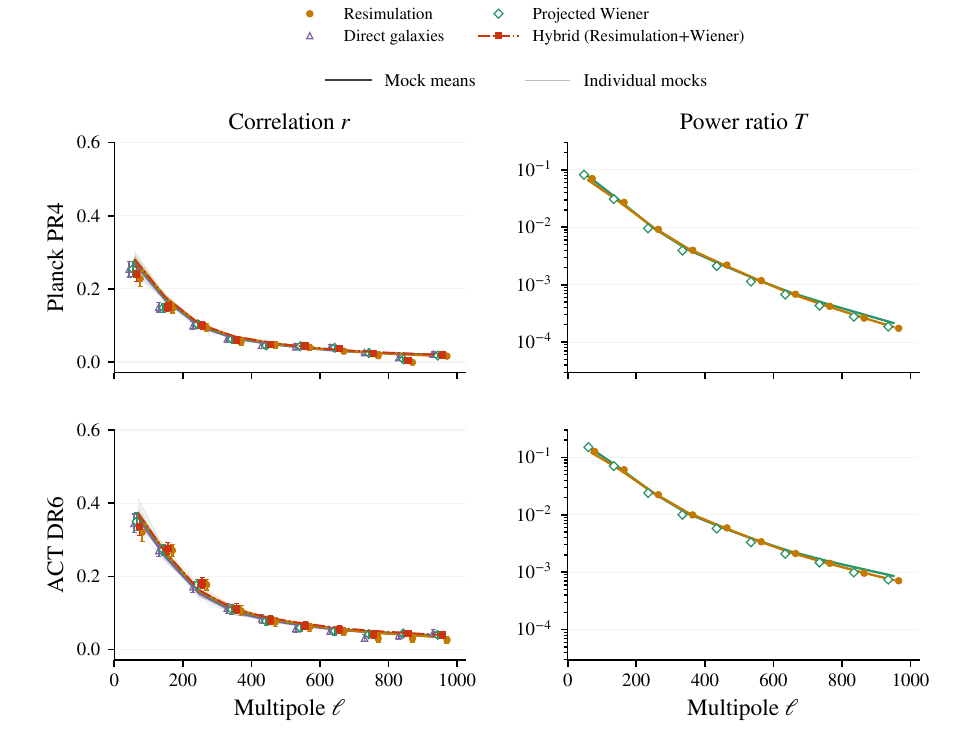}
\caption{\textbf{Observed CMB-lensing correlation and power ratio.} Rows show Planck PR4 (top) and ACT DR6 (bottom); columns show correlation $r$ and power ratio $T$. Observed points are offset horizontally for clarity. Direct galaxies appear only in normalization-independent $r$. Thick curves give noise-matched eleven-sky means---thin faint curves show individual noise-averaged mocks---for the resimulation, direct-galaxy, Wiener, and hybrid (resimulation+Wiener) predictions. For the mock curves, $T$ compares prediction power with full-depth lensing power including reconstruction noise, matching the observed comparison (Appendix~\ref{sec:noise-added-comparison}). Observed $r$ error bars use noise realizations at fixed predictions and measured normalization, retaining shared noise between bands and models. The methods give similar correlations, with the strongest correlations on large angular scales.}
\label{fig:cmb-mock-observed}
\end{figure}

Figure~\ref{fig:cmb-mock-observed} shows the measured correlations and power ratios. In $100\leq\ell<200$, our prediction reaches $r=0.146\pm0.013$ with Planck and $0.271\pm0.016$ with ACT.
The correlation amplitude fits give $S/N$ values of $16.0$ for Planck and $19.3$ for ACT, with $A=0.835\pm0.052$ and $0.937\pm0.049$, respectively (Table~\ref{tab:absolute-observed}). The Planck amplitude is below the mock expectation. Maus et al.~\cite{Maus2025DESILensing} also reported large-scale DESI LRG--CMB-lensing cross-correlations below predictions from galaxy clustering. We discuss the amplitude offset in Appendix~\ref{sec:reference-validation}.

Planck and ACT probe different parts of the reconstructed volume, overlapping approximately $5{,}405$ and $2{,}100\,\mathrm{deg}^2$ of the DESI catalogue, respectively (Table~\ref{tab:wl-areas}). Planck's sensitivity on large angular scales makes the treatment of DESI DR1's irregular footprint and spatially varying selection particularly relevant.

\begin{table}[tb]
\centering\small
\setlength{\tabcolsep}{4pt}
\begin{tabular}{lrrrr}
\toprule
Dataset & $\ell$ range & $\widehat A\pm\sigma_A$ & $S/N$ & $r_\mathrm{rep}$ \\
\midrule
Planck PR4 & 20--1{,}000 & $0.835\pm0.052$ & 16.02 & 0.146 \\
ACT DR6 & 40--1{,}000 & $0.937\pm0.049$ & 19.28 & 0.271 \\
\hline
HSC source 1 & 300--1{,}000 & $0.074\pm0.510$ & 0.14 & 0.002 \\
HSC source 2 & 300--1{,}000 & $0.984\pm0.079$ & 12.41 & 0.169 \\
HSC source 3 & 300--1{,}000 & $1.038\pm0.048$ & 21.66 & 0.261 \\
HSC source 4 & 300--1{,}000 & $1.110\pm0.048$ & 22.91 & 0.281 \\
HSC joint & 300--1{,}000 & $1.068\pm0.038$ & 28.14 & \multicolumn{1}{c}{--} \\
\bottomrule
\end{tabular}
\caption{Observed cross-correlation amplitudes and $S/N$ for the DESI resimulation. Representative $r$ uses $100$--$199$ for CMB lensing and $500$--$599$ for individual HSC bins.}
\label{tab:absolute-observed}
\end{table}

Our prediction reaches correlations comparable to direct galaxy projection and projected Wiener filtering of DESI DR1 LRGs. Their relative ordering varies with scale, and the Wiener prediction has similar power to our prediction across the retained CMB bands.
The resimulation--Wiener hybrid gives modest correlation gains over the constituent predictions in several bands, with the relative improvement varying with multipole.

The observed correlations are broadly reproduced by the noise-matched mocks. As Figure~\ref{fig:mock-accuracy} illustrates, limited reconstruction coverage and galaxy sampling noise can account for much of the reduction in $r$ from unity; CMB-lensing reconstruction noise lowers it further here. A low power ratio $T$ is also expected because the prediction contains only the reconstructed matter contribution, whereas the target power includes full-depth lensing and reconstruction noise.

These detections strengthen the observational connection between constrained realizations and CMB lensing.  To our knowledge, our work provides the highest reported $S/N$ values for CMB-lensing cross-correlations with constrained realizations. A BORG reconstruction of BOSS was qualitatively validated against Planck lensing~\cite{Lavaux2019}, while the BORG analysis of Quaia yielded an approximately $4\sigma$ template-amplitude detection~\cite{Andrews2026Quaia}. Manticore-Deep reports cumulative $S/N$ values of $7.4$ for Planck PR3 with its fiducial raw composite survey mask and $11.2$ with an alternative mask~\cite{McAlpine2026}. Our high sensitivity is influenced by differences in galaxy samples, lensing maps, reconstruction algorithms, angular scales, and covariance prescriptions.

\subsection{Detection forecasts}
\label{sec:cmb-forecasts}
We forecast SO detections using the nominal 93/145-GHz mid-frequency (MF) exposure intersected with the DESI random-weighted footprint. The public v3.1.1 noise curves assume five-year observations with a noniterative minimum-variance quadratic estimator~\cite{SO2018}.\footnote{See the \href{https://github.com/simonsobs/so_noise_models/tree/fac881eb5ee012673d8994443caa3c6ad7fac2b6/LAT_lensing_noise/lensing_v3_1_1}{SO lensing-noise tables v3.1.1} and \href{https://github.com/simonsobs/map_based_simulations/blob/main/202006_noise/README.md}{SO hit-map release documentation}.} Baseline and goal assume homogeneous noise at two design sensitivities; this configuration differs from enhanced SO~\cite{SOEnhanced2025}. Planck and ACT use released simulations on their own windows, with the covariance prescription of appendix~\ref{sec:lensing-statistics}. The scenarios therefore differ in geometry as well as noise.

\begin{figure}[tbp]\centering
\includegraphics[width=.75\textwidth]{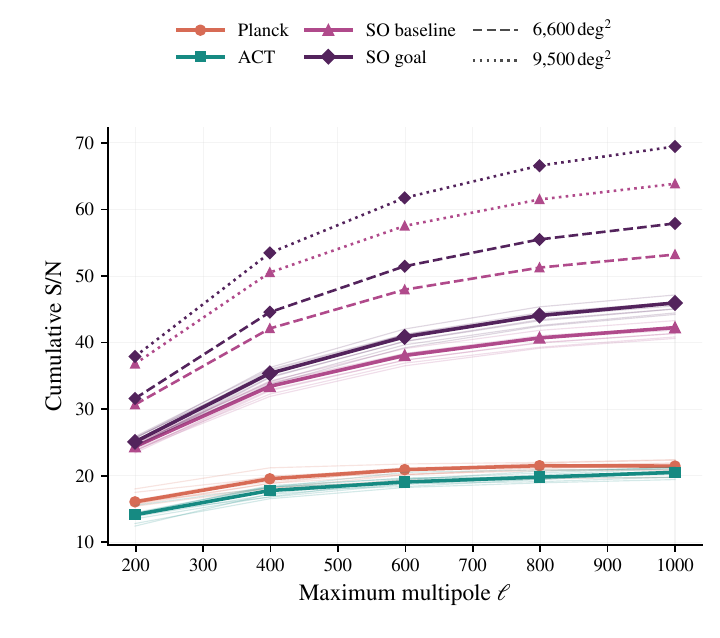}
\caption{\textbf{CMB-lensing detection forecasts.} Cumulative sensitivity to the predicted correlation. Large markers show medians; thin curves show individual mocks. Dashed and dotted curves extrapolate SO to catalogue overlaps of $6{,}600$ and $9{,}500\,\mathrm{deg}^2$, respectively.}
\label{fig:cmb-common-forecast}
\end{figure}

Figure~\ref{fig:cmb-common-forecast} shows cumulative sensitivity to the predicted correlation. Median sensitivities reach $42.25$ and $45.96$ for SO baseline and goal through $\ell=1{,}000$, compared with $21.44$ for Planck and $20.50$ for ACT. These compare with measured $S/N=16.0$ for Planck and $19.3$ for ACT; Planck's lower measured correlation amplitude partly accounts for its reduced $S/N$ relative to the forecast.

We also extrapolate to rounded SO planning overlaps of $6{,}600\,\mathrm{deg}^2$ for full DESI and $9{,}500\,\mathrm{deg}^2$ for DESI including its extension.\footnote{Planning overlaps from the \href{https://mwhite.berkeley.edu/Talks/archive/Edinburgh25_IfA.pdf}{DESI--SO footprint forecast}.}
These estimates scale the SO sensitivity by $\sqrt{A/A_{\rm cat}}$, where $A_{\rm cat}$ is its DESI catalogue overlap in Table~\ref{tab:wl-areas}, assuming unchanged reconstruction quality, radial coverage and noise per unit area.

Table~\ref{tab:absolute-forecasts} summarizes the CMB- and galaxy-lensing detection forecasts.
\begin{table}[tb]
\centering\small
\begin{tabular}{lrr}
\toprule
Dataset & $\ell$ range & Forecast $\widehat A/\sigma_A$ \\
\midrule
Planck PR4 & 20--1{,}000 & $21.44\pm0.75$ \\
ACT DR6 & 40--1{,}000 & $20.50\pm0.65$ \\
SO baseline & 20--1{,}000 & $42.25\pm0.78$ \\
SO goal & 20--1{,}000 & $45.96\pm0.85$ \\
HSC joint & 300--1{,}000 & $26.72\pm1.04$ \\
LSST Year~1 (Y1) & 20--1{,}000 & $55.11\pm0.81$ \\
LSST Year~10 (Y10) & 20--1{,}000 & $88.25\pm1.10$ \\
\bottomrule
\end{tabular}
\caption{\textbf{Lensing forecast sensitivities.} Sensitivities for the predicted correlation, including full-depth signal and measurement noise. Direct forecasts give the median $\pm$ sample standard deviation across skies. Joint HSC retains cross-source covariance. Survey assumptions are specified in sections~\ref{sec:cmb-forecasts} and~\ref{sec:galaxy-main}.}
\label{tab:absolute-forecasts}
\end{table}

\section{Galaxy weak lensing}
\label{sec:galaxy-main}
In this section, we compare predicted shear with the four HSC source bins (\S\ref{sec:galaxy-observed-comparison}). We then forecast the sensitivity of HSC and LSST (\S\ref{sec:galaxy-forecasts}).

\subsection{Comparing DESI predictions with observed galaxy lensing}
\label{sec:galaxy-observed-comparison}
\begin{figure}[tbp]\centering
\includegraphics[width=\textwidth]{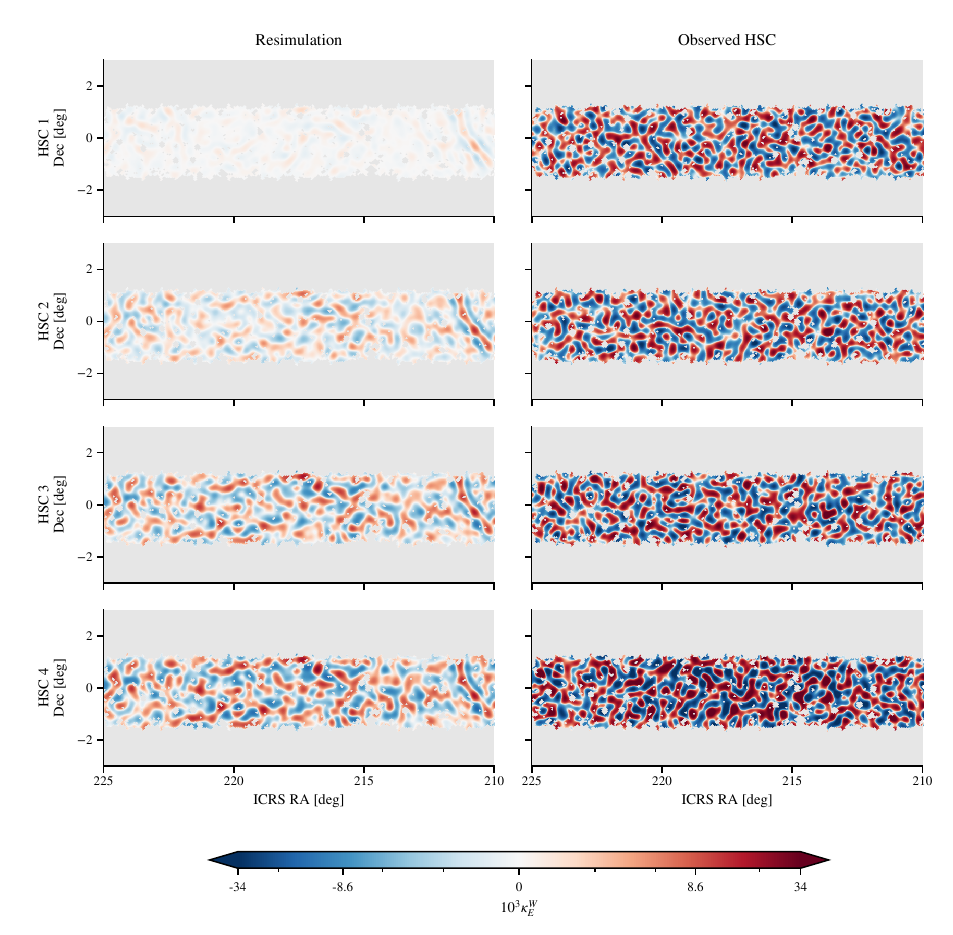}
\caption{\textbf{Predicted and observed HSC galaxy-lensing maps.} DESI resimulation predictions (left) and observed HSC shear (right) are shown as windowed convergence-equivalent E-mode maps, $\kappa_E^W$, with one source bin per row. All panels use the fixed GAMA15 view ($210^\circ<\mathrm{RA}<225^\circ$, $-3^\circ<\mathrm{Dec}<3^\circ$), the same catalogue-weighted spin operator within each source bin, and $300\leq\ell\leq1{,}000$. The shear window and its E/B mixing are retained. Colours use a common arcsinh stretch across all panels. Grey pixels have zero analysis weight. Observations contain shape noise and lensing outside the reconstructed interval. The predicted amplitude is smaller in the lower source bins because their lensing kernels overlap less with the DESI DR1 LRG volume.}
\label{fig:desi-hsc-maps}
\end{figure}

The reconstructed DESI interval spans approximately $0.4<z<1.1$, while the four HSC source selections are $(0.3,0.6]$, $(0.6,0.9]$, $(0.9,1.2]$ and $(1.2,1.5]$ in the catalogue photometric-redshift point estimate. Higher source bins weight more of the reconstructed matter; only $13.5$ per cent of the lowest bin's radial kernel weight lies within the reconstructed interval. We use the calibrated HSC Y3 source distributions and shear catalogue~\cite{Li2022HSCShear,Li2023,Dalal2023,Rau2023}, over a DESI catalogue overlap of $368.3$--$369.2\,\mathrm{deg}^2$ depending on source bin (Table~\ref{tab:wl-areas}). Measurements, mock comparisons and HSC forecasts retain $300\leq\ell\leq1{,}000$. As in the HSC Y3 cosmic-shear power-spectrum analysis, we exclude $\ell<300$, where significant B modes appear on roughly the scale of the camera field of view and may indicate pointing-dependent systematics~\cite{Dalal2023}. Figure~\ref{fig:desi-hsc-maps} compares predicted and observed E-mode maps after applying the same catalogue-weighted shear operator. A common colour scale shows how the source weights and observational noise change between bins.

\begin{figure}[tbp]\centering
\includegraphics[width=\textwidth]{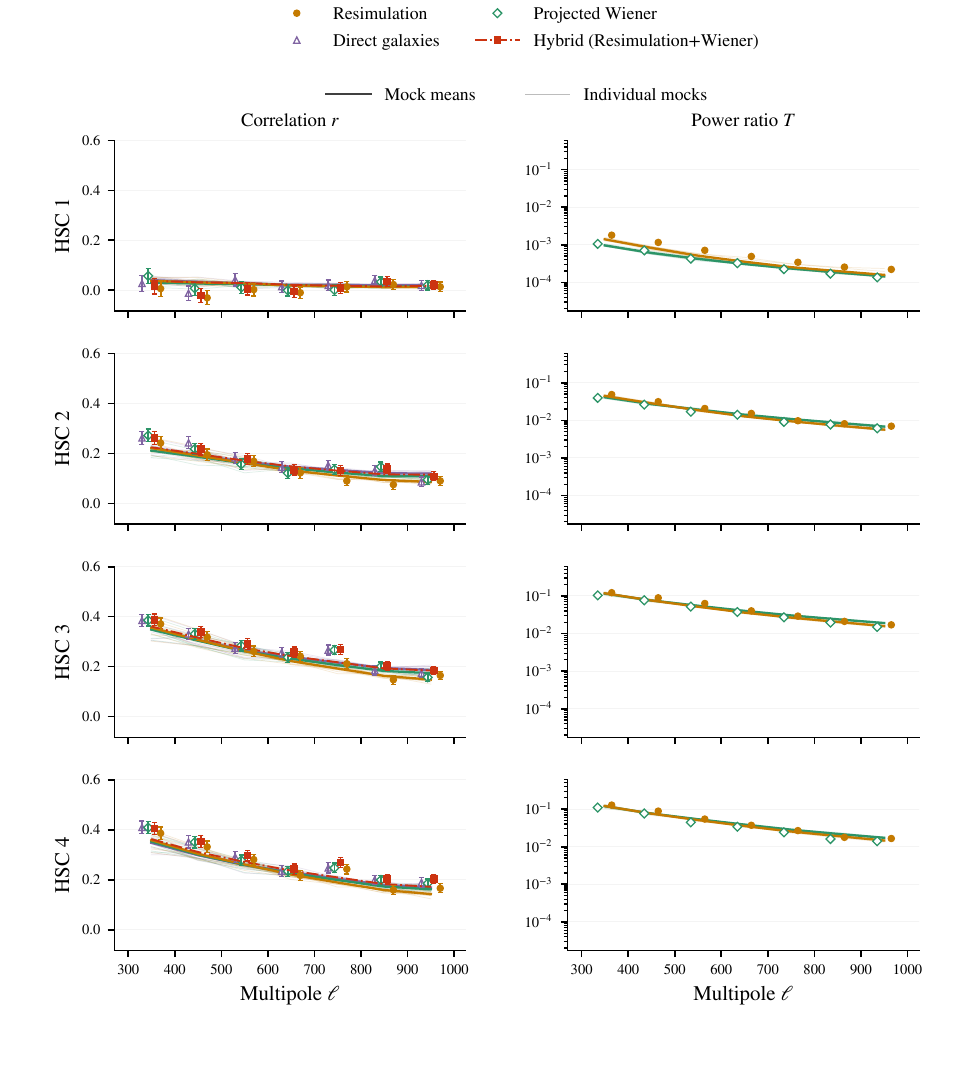}
\caption{\textbf{Observed HSC shear correlation and power ratio.} Rows show HSC source bins 1--4; columns show $r$ and power ratio $T$, in seven bands over $300\leq\ell\leq1{,}000$. Points are horizontally offset. Direct galaxies appear only in normalization-independent $r$. Solid curves show noise-matched eleven-sky means; thin faint curves show individual noise-averaged skies for the resimulation, direct-galaxy and Wiener predictions. For coloured mocks, $T$ is prediction power divided by full-depth, shape-noise-added E-mode power (appendix~\ref{sec:noise-added-comparison}). Observed $r$ errors show conditional shape-noise uncertainty. Observed $T$ has no conditional error. The methods give comparable correlations, strongest in the higher source bins. Red squares show the resimulation--Wiener hybrid with weights fitted to all eleven mocks; the red dash-dotted curve is its noise-matched leave-one-out mock mean. Hybrid error bars retain shared measurement noise and exclude uncertainty in the fitted weights.}
\label{fig:desi-hsc-gain}
\end{figure}

Figure~\ref{fig:desi-hsc-gain} shows the measured correlations and power ratios by scale and source bin. In $500\leq\ell\leq599$, our prediction reaches $r=0.261$ and $0.281$ in the two highest source bins.
The joint correlation amplitude fit gives $S/N=28.1$ and $A=1.068\pm0.038$, retaining correlations between the four source bins (Table~\ref{tab:absolute-observed}). The individual $S/N$ values in bins 2--4 are $12.4$, $21.7$ and $22.9$; bin 1 is consistent with zero.
The fitted amplitude and $S/N$ are stable across the tested reference profiles. Small source-redshift shifts have little effect, while a larger shift motivated by the published HSC cosmic-shear analysis changes the amplitude by about 10 per cent, with $S/N$ remaining approximately 27 (Appendices~\ref{sec:reference-validation} and~\ref{sec:hsc-photoz-sensitivity}).

Our prediction reaches correlations comparable to direct galaxy projection and projected Wiener filtering. In the observed data, direct galaxy projection gives slightly higher correlations than our prediction in most bands. The noise-matched mocks show the same ordering at $\ell\geq600$, but slightly favour our prediction at $\ell<600$ in bin~4 and at $\ell<400$ in bin~3. The Wiener prediction has somewhat less power than our prediction despite their similar correlations. The hybrid method improves the observed correlations; for example, for observed HSC bins~3 and~4, the resimulation--Wiener hybrid reaches $r=0.290$ and $0.297$ at $500\leq\ell\leq599$, compared with $0.261$ and $0.281$ for the resimulation and $0.284$ and $0.278$ for Wiener.

The observed correlations are broadly reproduced by the noise-matched mocks. As Figure~\ref{fig:mock-accuracy} illustrates, limited reconstruction coverage and galaxy sampling noise can account for much of the reduction in $r$ from unity; HSC shape noise lowers it further here. A low power ratio $T$ is also expected because the prediction contains only the reconstructed matter contribution, whereas the target power includes full-depth lensing and shape noise.

This detection establishes a connection between constrained realizations and independently observed galaxy shear. To our knowledge, this is the first cross-correlation of a constrained realization of a galaxy survey with observed weak-lensing shear. Earlier ELUCID work compared simulated shear statistics with Kilo-Degree Survey (KiDS) and Deep Lens Survey (DLS) measurements~\cite{Wei2018ELUCIDLensing}, while BORG shear inference was validated using simulated observations~\cite{Porqueres2021Shear}. 
%Here we move beyond validation on simulated observations: we reconstruct the matter field from observed DESI galaxies and correlate its lensing predictions directly with independent HSC shear measurements. 
Our high sensitivity is influenced by the reconstruction algorithm, HSC's source density, the overlap of its lensing kernels with the reconstructed DESI volume, and the joint analysis of four source bins.

\subsection{Detection forecasts}
\label{sec:galaxy-forecasts}
We use the mocks to estimate HSC sensitivity as a current-survey benchmark and forecast LSST detections over the current reconstructed volume, with catalogue overlaps in Table~\ref{tab:wl-areas}. The truth maps contain foreground through $z=4$; the covariance also includes a joint high-redshift contribution through $z=10$ (appendix~\ref{sec:galaxy-covariance-checks}). HSC uses its actual source windows and weighted per-pixel shape variance over $300\leq\ell\leq1{,}000$.

LSST Y1 and Y10 assume homogeneous effective densities of $10$ and $27\,\mathrm{arcmin}^{-2}$, respectively, per-component shape dispersion $0.26$, and Dark Energy Science Collaboration (DESC) design redshift distributions~\cite{DESC2018}. Each is a non-tomographic source sample on the configured Rubin extragalactic footprint with the same DESI random weights (appendix~\ref{sec:galaxy-calibration}). These are design forecasts with an assumed future footprint and depth. LSST retains $20\leq\ell\leq1{,}000$; the HSC $\ell\geq300$ cut addresses B modes in current HSC data and is not applied to the LSST design forecasts.

\begin{figure}[tbp]\centering
\includegraphics[width=.75\textwidth]{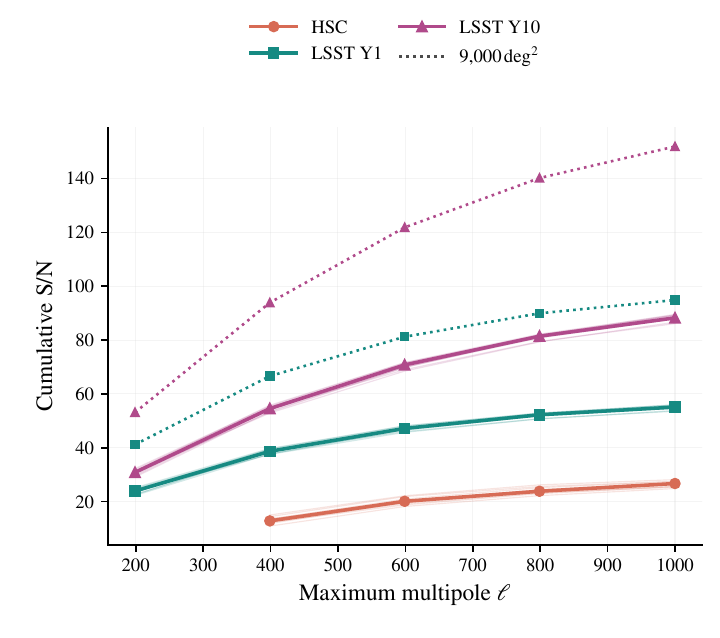}
\caption{\textbf{Galaxy-lensing detection forecasts.} Cumulative sensitivity to the predicted correlation. Large markers show medians; thin curves show individual mocks. HSC starts at $\ell=300$; LSST starts at $\ell=20$. Dotted curves extrapolate LSST Y1 and Y10 to a $9{,}000\,\mathrm{deg}^2$ catalogue overlap.}
\label{fig:wl-forecast}
\end{figure}

Figure~\ref{fig:wl-forecast} shows cumulative sensitivity to the predicted correlation. Median sensitivities reach $26.72$ for joint HSC and $55.11$ and $88.25$ for LSST Y1 and Y10 (Table~\ref{tab:absolute-forecasts}). The HSC expectation is close to the measured $S/N=28.1$.

The dotted curves extrapolate to the approximately $9{,}000\,\mathrm{deg}^2$ planning overlap between the DESI extension through 2028 and LSST Wide Fast Deep coverage~\cite{Truong2026DESIRubin}. Sensitivity scales with the square root of the area ratio relative to the current DESI catalogue overlap, assuming unchanged reconstruction quality, radial coverage and noise per unit area.

\FloatBarrier
\section{Velocities and the kSZ effect}
\label{sec:velocity-main}
In this section, we test the predicted velocities using velocity-weighted ACT aperture temperatures~\cite{Schaan2021CAP,RiedGuachalla2025LRG}. We present the profiles and their amplitudes, compare with conventional velocity reconstruction and existing DESI measurements~\cite{RiedGuachalla2025LRG,Qu2026LRG}, and assess the effects of tSZ deprojection and covariance assumptions. We follow many of the analysis choices of~\cite{RiedGuachalla2025LRG} to enable comparison with their continuity equation based DESI DR1 kSZ measurement.

We use the standard ACT DR6.02 NILC map and its tSZ-deprojected counterpart. Following~\cite{RiedGuachalla2025LRG} we use nine aperture radii between 1 and 6 arcmin and 825{,}580 LRGs from the released velocity catalogue. The velocities use the same $15\,h^{-1}\Mpc$ smoothing as the mock validation. We apply equation~\eqref{eq:observed-velocity-cap-draft} with uniform galaxy weights; Appendix~\ref{sec:velocity-ksz-development} details the selection and aperture measurement.

\begin{figure}[tbp]\centering
\includegraphics[width=.98\textwidth]{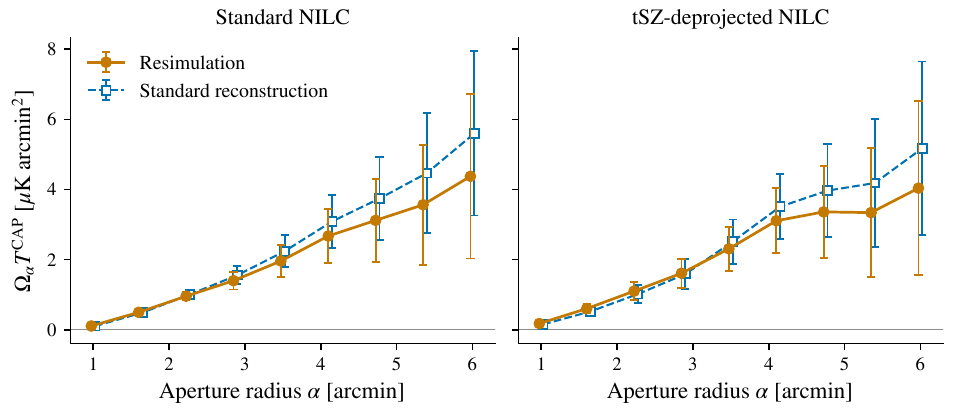}
\caption{\textbf{Velocity-weighted ACT temperature profiles.} Integrated CAP signal, $\Omega_\alpha T^{\rm CAP}$, in the standard (left) and tSZ-deprojected (right) ACT DR6.02 NILC maps, weighted by resimulation velocities (gold) or standard reconstruction (blue). Error bars use galaxy-bootstrap covariance; points are offset slightly for visibility.}
\label{fig:ksz-observed-main}
\end{figure}

Figure~\ref{fig:ksz-observed-main} shows a positive velocity-weighted temperature profile in both maps. The conventional-reconstruction profile lies slightly higher at large apertures. The two velocity estimates weight the same galaxies differently, potentially changing the contributions from gas in different environments. Hydrodynamical simulations could calibrate the relation between these profiles and the underlying gas distribution, and test whether combining them improves constraints on how feedback redistributes gas around galaxies.

To combine the correlated aperture measurements, we fit a single amplitude $\mathcal A$ multiplying the released Illustris reference profile~\cite{RiedGuachalla2025LRG}. Using galaxy-bootstrap covariance, the standard-map profile gives $\mathcal A=0.640\pm0.061$ and $S/N=10.44$.

\begin{table}[tbp]
\centering\small
\setlength{\tabcolsep}{6pt}
\begin{tabular}{lrr}
\toprule
Velocity prediction & $\mathcal A\pm\sigma_{\mathcal A}$ & $(S/N)_{\rm boot}$ \\
\midrule
Resimulation & $0.640\pm0.061$ & $10.44$ \\
Standard reconstruction & $0.642\pm0.062$ & $10.42$ \\
\bottomrule
\end{tabular}
\caption{Profile amplitudes and $S/N$ for the standard ACT DR6.02 NILC map, using identical galaxies, uniform galaxy weights, and CAP radii. Fits use the released Illustris reference profile and shared galaxy-bootstrap covariance.}
\label{tab:matched-temperature-profiles}
\end{table}

Table~\ref{tab:matched-temperature-profiles} applies both predictions to identical galaxies, temperatures, weights, and aperture radii; resimulation gives an $S/N$ comparable to conventional reconstruction based on the continuity equation.
Using the updated ACT+Planck DR6.02 needlet-ILC temperature maps, conventional reconstruction gives $S/N=10.42$, compared with $9.8$ reported using DR6.01 harmonic-ILC maps~\cite{RiedGuachalla2025LRG}.

The tSZ-deprojected profile gives $\mathcal A=0.689\pm0.132$ and $S/N=5.21$, retaining a positive signal with reduced precision. For the standard-map profile, spatial-block covariance checks give $S/N=9.45$--$11.58$ (Appendix~\ref{sec:temperature-covariance}). The results are robust to velocity smoothing scales between 10 and $17.5\,h^{-1}\Mpc$.

These detections strengthen the observational connection between constrained realizations and the kSZ effect. To our knowledge, our work provides the highest reported $S/N$ for a kSZ measurement from a constrained realization of an external galaxy survey. Earlier velocity-weighted temperature measurements reached approximately $2\sigma$ with BORG and Planck spectral matching independent component analysis (SMICA) maps~\cite{Nguyen2020KSZ}, and a median $3.5\sigma$ with Manticore-Deep and Planck temperatures at cluster positions~\cite{McAlpine2026}. Our high sensitivity is influenced by differences in galaxy and cluster samples, temperature maps, reconstruction algorithms, aperture choices, and covariance prescriptions.

Denser galaxy samples, such as the DESI BGS, can improve the recovery of small-scale velocities. In this regime, resimulation could significantly outperform standard velocity reconstruction and increase the sensitivity of kSZ measurements~\cite{Bayer2023Velocity}.

\FloatBarrier
\section{Conclusions}
\label{sec:discussion}
\label{sec:conclusions}
We have constructed the first constrained realization based on DESI observations by gravitationally evolving the initial field inferred by neural reconstruction of DR1 LRGs. This connects the observed galaxy distribution to predictions for matter, lensing, and velocities, which we test against independent observations.

All of these predictions follow from the same evolution of the reconstructed initial field. We measure correlation $S/N=16.0$ in Planck PR4, $19.3$ in ACT DR6, and $28.1$ in HSC Y3. Correlations reach $r\simeq0.26$--$0.28$ in the two highest HSC source bins around $\ell=550$. 
The predicted velocities yield positive velocity-weighted ACT temperature profiles, reaching $S/N=10.44$. 

To our knowledge, our CMB-lensing and kSZ results have the highest reported $S/N$ from a constrained realization of an external galaxy survey, and our galaxy-lensing result is the first such cross-correlation.
The resimulation achieves lensing correlations comparable to direct galaxy projection and projected Wiener filtering (Figures~\ref{fig:cmb-mock-observed} and~\ref{fig:desi-hsc-gain}), and a kSZ $S/N$ comparable to continuity-equation-based velocity reconstruction. We find complementarity between these methods, showing improved correlations by combining the resimulated and Wiener field in a hybrid approach.

On the current analysis footprints, the SO baseline and goal forecasts give median sensitivities of $42.3$--$46.0$ through $\ell=1{,}000$, while the LSST Y1 and Y10 forecasts give $55.1$ and $88.3$.
Broader redshift coverage would extend the reconstructed volume, while denser galaxy sampling would improve recovery on smaller scales. Higher-redshift reconstruction would supply more of the CMB-lensing kernel. Lower-redshift galaxies, such as BGS~\cite{Hahn2023BGS}, would probe the foreground of the lower lensing source bins and motivate velocity tests at smaller smoothing scales to outperform the traditional baselines.

While we used a deterministic estimate of the posterior mean initial field, future analyses could jointly sample initial conditions, cosmological parameters and astrophysical parameters governing galaxy bias and gas physics, propagating their uncertainties into the evolved predictions. Evolving posterior realizations before averaging can better capture nonlinear structure by retaining the effects of fluctuations absent from the mean initial field. Conditional diffusion and stochastic interpolant methods offer routes to sampling these initial-field fluctuations in a neural reconstruction context~\cite{Legin2024,CuestaLazaro2024Interpolants,Doeser2026Reliability}.

Joint reconstruction could combine galaxies, lensing, and velocity-sensitive observations to constrain the initial conditions and cosmology together~\cite{Bayer2023Velocity,Porqueres2022Lensing,Contreras2023KSZ}. While our reconstruction uses galaxies alone, future analyses could leave individual observables out of a joint fit to test how well the others predict them. 
%Multi-probe lightcones, such as HalfDome~\cite{Bayer2024} provide a setting to perform this inference. 
Hydrodynamical evolution of reconstructed initial conditions~\cite{Byrohl2025CosmosTNG} would further extend these predictions to the baryonic Universe~\cite{Lee2022FRB,Khrykin2024FLIMFLAM}, including Lyman-$\alpha$ absorption and tSZ signals. Our DESI digital twin thus provides a starting point for this broader programme: a common dynamical model connecting the galaxies, matter, motions, and gas that make up our observed Universe.

\FloatBarrier
% Survey credits apply to the upstream products; no personal funding is inferred.
\acknowledgments
We thank Gerrit Farren and Uroš Seljak for useful discussion.
AEB acknowledges the use of OpenAI's ChatGPT and Codex (with model GPT-6-Astra), which assisted with software development and manuscript preparation.
AEB is supported by the National Science Foundation (NSF) under Cooperative Agreement PHY-2019786 (The NSF AI Institute for Artificial Intelligence and Fundamental Interactions). DJE’s contributions were supported by U.S. Department of Energy grant DE-SC0007881 and as a Simons Foundation Investigator.
The computations reported in this paper were performed using resources made available by the Flatiron Institute. 

We thank the Planck, ACT and HSC teams for the lensing, temperature and shear data~\cite{Carron2022,PlanckNPIPE2020,Madhavacheril2023,Qu2023,Farren2023,PlanckCompSep2020,Coulton2024,Aihara2022PDR3,Li2022HSCShear,Bosch2018HSC,Bosch2019LSST,Li2023,Dalal2023,Rau2023}. We acknowledge the Legacy Archive for Microwave Background Data Analysis (LAMBDA) at the National Aeronautics and Space Administration (NASA) for CMB data resources. We thank Toshiya Namikawa for the SO design-noise curves~\cite{SO2018} and acknowledge the SO hit maps and LSST DESC forecast definitions~\cite{DESC2018}. This work uses FastPM~\cite{Feng2016,Bayer2021FastPM}, healpy and Hierarchical Equal Area isoLatitude Pixelation (HEALPix)~\cite{Zonca2019,Gorski2005}.

% DESI explicitly supplies this block for reuse in publications/derived works.
% Source: https://data.desi.lbl.gov/doc/acknowledgments/ (retrieved 2026-10-05).
% Credits below concern the upstream survey, not the author's personal funding.
This research used data obtained with DESI. DESI construction and operations is managed by the Lawrence Berkeley National Laboratory. This material is based upon work supported by the U.S. Department of Energy (DOE), Office of Science, Office of High-Energy Physics, under Contract No. DE--AC02--05CH11231, and by the National Energy Research Scientific Computing Center, a DOE Office of Science User Facility under the same contract. Additional support for DESI was provided by the U.S. NSF, Division of Astronomical Sciences under Contract No. AST-0950945 to the NSF's National Optical-Infrared Astronomy Research Laboratory; the Science and Technology Facilities Council of the United Kingdom; the Gordon and Betty Moore Foundation; the Heising-Simons Foundation; the French Alternative Energies and Atomic Energy Commission (CEA); the National Council of Humanities, Science and Technology of Mexico (CONAHCYT); the Ministry of Science and Innovation of Spain (MICINN), and by the DESI Member Institutions: \url{www.desi.lbl.gov/collaborating-institutions}. The DESI collaboration is honored to be permitted to conduct scientific research on I'oligam Du'ag (Kitt Peak), a mountain with particular significance to the Tohono O'odham Nation. Any opinions, findings, and conclusions or recommendations expressed in this material are those of the author(s) and do not necessarily reflect the views of the U.S. NSF, the U.S. DOE, or any of the listed funding agencies.

% HSC PDR3 requested acknowledgment, verbatim from
% https://hsc-release.mtk.nao.ac.jp/doc/index.php/acknowledging-hsc__pdr3/ (checked 2026-12-07).
The Hyper Suprime-Cam (HSC) collaboration includes the astronomical communities of Japan and Taiwan, and Princeton University. The HSC instrumentation and software were developed by the National Astronomical Observatory of Japan (NAOJ), the Kavli Institute for the Physics and Mathematics of the Universe (Kavli IPMU), the University of Tokyo, the High Energy Accelerator Research Organization (KEK), the Academia Sinica Institute for Astronomy and Astrophysics in Taiwan (ASIAA), and Princeton University. Funding was contributed by the FIRST program from the Japanese Cabinet Office, the Ministry of Education, Culture, Sports, Science and Technology (MEXT), the Japan Society for the Promotion of Science (JSPS), Japan Science and Technology Agency (JST), the Toray Science Foundation, NAOJ, Kavli IPMU, KEK, ASIAA, and Princeton University. This paper makes use of software developed for Vera C. Rubin Observatory. We thank the Rubin Observatory for making their code available as free software at \url{http://pipelines.lsst.io/}. This paper is based on data collected at the Subaru Telescope and retrieved from the HSC data archive system, which is operated by the Subaru Telescope and Astronomy Data Center (ADC) at NAOJ. Data analysis was in part carried out with the cooperation of Center for Computational Astrophysics (CfCA), NAOJ. We are honored and grateful for the opportunity of observing the Universe from Maunakea, which has the cultural, historical and natural significance in Hawaii.

\paragraph{Data and software availability.}
The FastPM and Abacus resimulations of the DESI data and mocks presented in this work will be made publicly available upon publication. The Planck and ACT products, HSC shear catalogue and HSC source distributions are available through the cited survey releases. Original HalfDome products are distributed through its simulation data portal. The SO and LSST inputs are forecast noise, footprint and source-distribution models rather than observations.

\appendix
\section{Lensing statistics and covariance}
\label{sec:lensing-statistics}
\label{sec:cmb-mask-covariance}
These methods apply to CMB and galaxy lensing; appendices~\ref{sec:cmb-release-checks} and~\ref{sec:galaxy-support} give probe-specific calibration.

\subsection{Measured correlations and amplitude fits}
\label{sec:uncertainties}
The measurement vector $\boldsymbol x$ collects multipole bands and, for joint galaxy-lensing fits, source bins. For observed detections, we fit the prediction--data cross-bandpowers $C^{pd}$ directly; forecasts use the normalized correlation coefficients $r=C^{pd}/\sqrt{C^{pp}C^{dd}}$. We fit $\boldsymbol x=A\boldsymbol t+\boldsymbol\epsilon$, where $\boldsymbol t$ is a fixed mock reference profile in the same units and $\boldsymbol\epsilon$ represents fluctuations. The amplitude estimator and its variance are
\begin{equation}
 \widehat A=\boldsymbol w^{\mathsf T}\boldsymbol x,
 \qquad
 \boldsymbol w=\frac{V_{\rm ref}^{-1}\boldsymbol t}
 {\boldsymbol t^{\mathsf T}V_{\rm ref}^{-1}\boldsymbol t},
 \qquad
 \sigma_A^2=\boldsymbol w^{\mathsf T}V\boldsymbol w.
 \label{eq:common-amplitude}
\end{equation}
The prediction map specifies the spatial structure and $\boldsymbol t$ its expected cross-correlation across bands. The design covariance $V_{\rm ref}$ sets the weights assigned to the measurements, while the measurement covariance $V$, with elements $V_{ij}=\operatorname{Cov}(x_i,x_j)$, determines the uncertainty of the fitted amplitude. Both covariances retain correlations between bands and, where relevant, predictions and source bins. For CMB lensing, independent subsets of the release simulations set the weights and calibrate the amplitude uncertainty. For HSC, we calculate the covariance from mock-averaged full-depth shear power spectra and catalogue shape noise, propagated through the fixed prediction and survey response. Section~\ref{sec:absolute-null} describes both procedures. Thus $A=1$ reproduces the reference and $A=0$ denotes zero signal along it.

The observed reference averages all eleven HalfDome skies. For mock amplitudes and forecasts, we use leave-one-out references: each sky is evaluated against the mean of the other ten. For CMB and galaxy lensing, we average the cross-profile per unit root-mean-square (RMS) prediction amplitude and restore the DESI prediction normalization in each multipole band and, for galaxy lensing, source bin:
\begin{equation}
 t^{\rm DESI}=\sqrt{C^{pp,\rm DESI}}\,
 \frac{1}{11}\sum_{s=1}^{11}\frac{C^{p\kappa,s}}{\sqrt{C^{pp,s}}}.
\end{equation}
Here $C^{p\kappa,s}$ and $C^{pp,s}$ are mock prediction--truth and prediction auto-bandpowers. For galaxy lensing, these bandpowers are evaluated after applying the catalogue-weighted shear operator. The same leave-one-out procedure applies to mock-derived signal power spectra used in the covariance. Section~\ref{sec:noise-added-comparison} gives the forecast normalization.

\subsection{Signal-to-noise ratios and simulation calibration}
\label{sec:absolute-null}
The absolute lensing null is chance alignment of a fixed prediction with an independent full-depth sky, including measurement noise. We report $S/N=\widehat A/\sigma_A$.

\paragraph{Planck and ACT.}
We use the lensing-reconstruction simulations provided by Planck and ACT, which include simulated lensing signal and reconstruction noise (Appendix~\ref{sec:cmb-release-checks}). In fixed release order, the first 240 Planck or 200 ACT simulations determine $V_{\rm ref}$ and the weights. With these weights fixed, the remaining $n=240$ or $200$ simulations calibrate the scalar variance. For compressed nulls $y_j=\boldsymbol w^{\mathsf T}\boldsymbol x_j^{\rm null}$, we use
\begin{equation*}
 \sigma_A^2=\frac{1}{n}\sum_{j=1}^{n}y_j^2.
\end{equation*}
The variance is measured about the specified zero null, without fitting a simulation mean. At fixed weights, the release ensembles determine noise and null standard deviations to a few per cent. The scalar null means are consistent with zero.

\paragraph{HSC.}
The analytic covariance combines full-depth shear spectra, including cross-source correlations, with calibrated catalogue shape moments through the spin operator. Shear contributes 52 per cent of the joint-amplitude variance for our HSC prediction. No simulation covariance is inverted.

\paragraph{Forecast sensitivities.}
Forecast covariances describe a full-depth lensing sky independent of the fixed prediction, including measurement noise. We use full release simulations for Planck and ACT, Gaussian lensing signal plus homogeneous design noise for SO, and lensing signal plus shape noise for shear. SO and LSST forecasts hold reconstruction quality fixed under the survey assumptions in sections~\ref{sec:cmb-forecasts} and~\ref{sec:galaxy-main}; residual foreground and source-calibration uncertainties are omitted.

\subsection{Angular response, covariance and noise-added comparisons}
\label{sec:angular-operator}\label{sec:covariance-operator}\label{sec:noise-added-comparison}\label{sec:covariance-validation}
Maps are analysed at $N_{\rm side}=1{,}024$, without additional pixel-window deconvolution. The spectra retain the angular window, with the same operator for all predictions within a comparison. Matter slabs use volume-weighted shell contrasts with the mean over the reconstructed region removed. Appendix~\ref{sec:support-robustness} gives the angular windows.

We first form bandpowers from spectra with normalized $2\ell+1$ weights and then calculate $r$ and $T$ (Section~\ref{sec:comparison-metrics}). The ten display bands are $20$--$99$, $100$--$199$,\ldots, $800$--$899$, and $900$--$1{,}000$, with inclusive endpoints; ACT instead starts at $40$--$99$, following its recommended lower cut. HSC comparisons retain the seven bands from $300$--$399$ through $900$--$1{,}000$; the LSST design forecasts retain all ten.

With each prediction held fixed, the measured cross-bandpowers are linear in the target lensing sky. Let $i$ and $j$ label measurements, each specifying a prediction and multipole band. The harmonic response $h_{i,\ell m}$ describes how target mode $(\ell,m)$ contributes to measurement $i$. It includes the prediction, survey window, prefilters and monopole/dipole operations, and is computed using the adjoint of the full iterative transform.

Input modes $2\leq\ell\leq2{,}000$ enter before masking and the output cuts above; higher-mode leakage is omitted.

\paragraph{Signal covariance.}
The signal covariance sums the power in each sky mode weighted by its contribution to both measurements. For an isotropic Gaussian full-depth convergence field with power spectrum $C_\ell^{\kappa\kappa}$,
\begin{equation}
 V^{\rm sig}_{ij}=\sum_{\ell}\sum_{m=0}^{\ell}(2-\delta_{m0})
 C_\ell^{\kappa\kappa}\operatorname{Re}(h_{i,\ell m}^{*}h_{j,\ell m}).
\end{equation}
The factor $2-\delta_{m0}$ accounts for the negative-$m$ partners of a real sky, counting $m=0$ once and $m>0$ twice. This retains prediction phases and mask-induced covariance between measurements, and is exact for the discrete operator and assumed Gaussian sky model. The signal power spectra are averaged from unwindowed full-depth mocks, using the leave-one-out procedure in Section~\ref{sec:uncertainties} when evaluating a mock. We treat these estimated power spectra as fixed when calculating the covariance.

\paragraph{Measurement noise.}
Observed figure errors use reconstructed-minus-input CMB residuals as additive noise, holding predictions and measured target auto-power fixed. The same residual acts on all predictions, retaining their shared noise covariance.
We also use these residuals for noise-added mocks, treating them as independent of the mock signal; galaxy shape noise follows appendix~\ref{sec:galaxy-covariance-checks}.

\paragraph{Matching the normalization.}
Applying the same denominator rescaling to the measurements, reference and covariance preserves $\widehat A$ and its uncertainty. Forecast denominators use noiseless full-depth truth; observed figure errors use the measured noisy target. For each cumulative forecast range, we average profiles and design covariance models in common coordinates: $C^{p\kappa}/\sqrt{C^{pp}}$ for both CMB and galaxy lensing. The mock being evaluated retains its own full signal-plus-noise covariance.

\paragraph{Noise-added mock comparisons.}
We add noise realization $n_k$ to mock truth $t_s$, forming $d_{sk}=t_s+n_k$, and evaluate $r$ from eq.~\eqref{eq:common-metrics} with the same target for all predictions.
Each realization recomputes the denominator, including $C^{d_{sk}d_{sk}}=C^{t_st_s}+2C^{t_sn_k}+C^{n_kn_k}$. The cross term vanishes on average for independent noise, but not in an individual realization.

\paragraph{Covariance checks.}
Small-grid Gaussian controls reproduce analytic variances within sampling precision; adjoint identities and direct shared-residual propagation check the response at the analysis resolution. These validate the numerical calculation within the assumed model; appendix~\ref{sec:galaxy-covariance-checks} gives the shear-specific checks.

\subsection{Mock amplitudes and reference-profile sensitivity}
\label{sec:reference-validation}
We test sensitivity to the reference profile by omitting each mock in turn while holding the observed fields, windows, scale cuts, and design covariance fixed. The fitted amplitudes remain stable, with consistent $S/N$ spanning $16.01$--$16.03$ for Planck, $19.26$--$19.30$ for ACT, and $28.13$--$28.15$ for joint HSC. For HSC, references from separate cross-validation folds give similar results.

The Planck amplitude remains below the mock expectation. We trace part of the Planck shortfall to the LRG2 redshift bin at $100\leq\ell<200$. Low-multipole deficits relative to clustering-based predictions have also been reported for DESI DR1 LRGs~\cite{Maus2025DESILensing}, using different predictions and windows. Residual selection effects associated with the irregular DR1 footprint and spatially varying spectroscopic completeness could contribute to the large-scale shortfall. Restricting the analysis to the common Planck--ACT footprint gives a Planck amplitude consistent with unity. Repeating the analysis with DESI DR2 will help test this more thoroughly.

\FloatBarrier
\section{CMB-lensing release simulations}
\label{sec:cmb-release-checks}
We use the 480 reconstruction--input simulation pairs released with the 2018-like Planck PR4 map and the 400 released ACT pairs~\cite{Carron2022,Madhavacheril2023,Qu2023}, with the same windows and operator as the observations. Planck harmonics are rotated from Galactic to equatorial coordinates, and released harmonics receive one analysis pixel window. Full reconstructions calibrate the detection null with the independent split in section~\ref{sec:absolute-null}; reconstructed-minus-input residuals supply measurement-noise errors and noise-added mocks. These tests condition on the released noise, foreground and calibration model. We apply no fitted amplitude correction to the observed maps.

The ratio of ensemble-mean reconstructed--input cross-power to input auto-power ranges from $0.978$ to $1.001$ for Planck and $1.006$ to $1.009$ for ACT. The lowest Planck band gives $0.9779\pm0.0015$, with Monte Carlo uncertainty on the mean. These responses are close to unity, suggesting that a simple multiplicative calibration error does not explain the low Planck amplitude. This check does not fully characterize mixing between angular scales introduced by the survey window.

We test for foreground contamination and reconstruction systematics with ACT curl, polarization-only, and cosmic infrared background (CIB)-deprojected maps, using all 400 matched simulations. Curl and polarization-only use the primary window; CIB uses its release-valid intersection for both maps, predictions and simulations. For each ten-band vector, probabilities to exceed (PTEs) use the predictive $F_{10,390}$ calibration for a Gaussian release-vector model with 400 simulations.
For our prediction, the PTEs are $0.156$ for curl, $0.648$ for polarization-only minus baseline and $0.882$ for CIB-deprojected minus baseline. The results are stable to excluding curl input modes below $\ell=40$ and to approximate band-response corrections. The map variants also respond differently to the lensing signal, so differences between them cannot be attributed solely to foreground contamination.

\FloatBarrier
\section{Galaxy-lensing operators and checks}
\label{sec:galaxy-support}
\subsection{Sources, calibration and windows}
\label{sec:galaxy-calibration}
The HSC \texttt{hsc\_y3\_zbin} selections bin the minimum-risk point estimate~\cite{Tanaka2018HSCPhotoz} of the Deep Neural Net Photometric Redshift (dNNz) estimator into $(0.3,0.6]$, $(0.6,0.9]$, $(0.9,1.2]$ and $(1.2,1.5]$, after removing galaxies with broad dNNz or Mizuki~\cite{Tanaka2015Mizuki} redshift posteriors and likely binary stars~\cite{Li2023,Dalal2023}. We use the released Fourier-space source distributions~\cite{Dalal2023,Rau2023}. We apply these global distributions to the DESI overlap without recalibrating its redshift-dependent selection or spatial weights. Intrinsic galaxy alignments, which we do not model, can also contribute to the E-mode correlations.

For source bin $s$, catalogue calibration is
\begin{equation}
 \gamma_s=\frac{[\langle e\rangle_w/(2\mathcal R_s)-\langle c\rangle_w]/(1+\langle m\rangle_w)
                 -a_{{\rm sel},s}\langle e_{\rm PSF}\rangle_w}
                 {1+m_{{\rm sel},s}}.
 \label{eq:hsc-calibration}
\end{equation}
Here $e$ and $e_{\rm PSF}$ are galaxy and point-spread-function (PSF) model ellipticities, $\mathcal R_s=1-\langle e_{\rm rms}^2\rangle_w$ is responsivity, $c$ and $m$ correct additive and multiplicative bias, and $a_{{\rm sel},s}$ and $m_{{\rm sel},s}$ correct selection effects. Averages use retained sources with weights $F(p_i)w_i$, where $w_i$ is the original HSC weight and $F$ the DESI random weight (appendix~\ref{sec:support-robustness}). Calibration moments remain fixed for shape errors. Before pixel averaging, ellipticities are converted from east/north to the COSMO polarization convention (south/east) and parallel transported. Catalogue flags impose the published B-mode exclusion region.

The angular window is
\begin{equation}
 W_s(p)=\frac{F(p)\sum_{i\in(s,p)}w_i}{\langle F(p)\sum_{i\in(s,p)}w_i\rangle_{\rm occupied}}.
\end{equation}
Each map carries one window factor, with its square entering the component-noise variance. Covariance uses the full spin response. Predictions additionally carry radial weights, so omitting matter outside the reconstruction mask also omits its nonlocal shear.

In our harmonic convention, the unwindowed predicted spin-2 shear has $E_{\ell m}=f_\ell\kappa_{\ell m}$ and $B_{\ell m}=0$, where $f_\ell=\sqrt{(\ell+2)(\ell-1)/[\ell(\ell+1)]}$ for $\ell\geq2$. We synthesize this shear before applying the catalogue window. Weighted spin analysis of predictions and calibrated observed shear, followed by division by $f_\ell$, gives the convergence-equivalent E field used in the spectra. Windowing retains mode coupling and E/B mixing, so the windowed prediction need not have zero B mode.

The LSST angular window is $F$ multiplied by the configured Rubin extragalactic footprint. Its source distribution is $n(z)\propto z^2\exp[-(z/z_0)^\alpha]$, with $(z_0,\alpha)=(0.13,0.78)$ for Y1 and $(0.11,0.68)$ for Y10~\cite{DESC2018}. The footprint is the union of the \texttt{lowdust}, \texttt{virgo} and \texttt{euclid\_overlap} regions of the Rubin scheduler geometry\footnote{\href{https://github.com/lsst/rubin_scheduler/blob/39956ba533bd9a97617916aaafb9878a23ae2018/rubin_scheduler/scheduler/utils/sky_area.py}{Rubin scheduler footprint code}, at the revision used here.}. This geometry specifies the planned angular coverage. All six source kernels use the same source-kernel shell grid and available foreground shells through $z=4$.

\subsection{Shear covariance and validation}
\label{sec:galaxy-covariance-checks}
We apply appendix~\ref{sec:lensing-statistics} with source-dependent spin windows. The mock maps include foreground matter through $z=4$. We include the linear-theory contribution from $4<z\leq10$ in the joint source-bin covariance, treating it as independent of the lower-redshift foreground. Shape noise uses weighted per-pixel second moments and squared calibration responses; exclusive HSC bins have independent shape noise and correlated foregrounds. Noise-added overlays follow appendix~\ref{sec:noise-added-comparison}. Direct and adjoint cross-bandpowers and shared-noise propagation agree at analysis resolution.

An independent check uses one rotation from each of 108 released HSC Y3 ray-tracing skies~\cite{More2023,Takahashi2017}, independent of the DESI prediction. We retain the adopted calibration, analysis and amplitude weights, keeping all six fields and four bins together. The joint-amplitude scatter for our prediction is about 7 per cent below the analytic prediction. Different ray-tracing cosmology and source redshifts make this a check of covariance scale across simulation families. Some simulated skies share the same underlying volume and are therefore not fully independent.

\subsection{B-mode and PSF diagnostics}
\label{sec:hsc-current-nulls}
We cross our prediction with observed B modes over $300\leq\ell\leq1{,}000$, normalized by $\sqrt{C^{pp}C^{EE}}$ with fixed prediction and observed E-mode powers. We account for cut-sky E-to-B mixing with an independent E-sky null and leakage from our predicted E sky. Each uses the full Gaussian E-signal covariance propagated through the B operator plus calibrated shape noise. Across bins and these two nulls, PTEs span $0.322$--$0.944$.

Cross-correlating observed E shear with the fixed PSF-model ellipticity at galaxy positions gives PTEs $0.027$, $0.436$, $0.069$ and $0.700$ in source-bin order, with the same signal-plus-shape covariance. The first-bin value warrants caution; it is the smallest of four correlated, unadjusted PSF tests. Selections remain fixed. The PSF test uses model ellipticities; stellar PSF residuals and higher-order moments are not tested.

\subsection{Source-redshift sensitivity}
\label{sec:hsc-photoz-sensitivity}
We use the \texttt{wl\_0}--\texttt{wl\_3} tracers in the released HSC Y3 Fourier-space data vector, \texttt{hsc\_y3\_\allowbreak fourier\_space\_\allowbreak data\_vector.sacc}~\cite{Dalal2023}, normalizing their integrals without shifting the redshift knots. These include baseline photometric calibration and clustering information from luminous red galaxies selected with the Cluster finding algorithm based on Multi-band Identification of Red-sequence gAlaxies (CAMIRA) in bins 1--3~\cite{Rau2023}; the additional cosmic-shear posterior shifts of Dalal et al.~\cite{Dalal2023} are not applied.

We test $n_\Delta(z)=n_0(z+\Delta)$, where negative $\Delta$ moves sources to higher redshift. One-bin shifts use the published calibration scales $(0.024,0.022,0.031,0.034)$; a separate stress test uses the cosmic-shear posterior shifts $(0,0,-0.076,-0.157)$~\cite{Rau2023,Dalal2023}. We first vary the assumed distributions, keeping the DESI field, galaxies, windows and cuts fixed while updating predicted shear, references and signal covariance. Mock true source distributions and shared shape-noise draws remain fixed.
The one-bin shifts give observed joint $A=1.044$--$1.090$, compared with $1.068$ at baseline, while the cosmic-shear posterior shifts lower it to $0.965$, still with $S/N=27.3$.
A complementary test instead varies the mock true source distributions, changing only the reference profile used to fit the unchanged observed cross-correlations. The one-bin shifts give $A=1.044$--$1.091$ and the cosmic-shear posterior shifts give $0.966\pm0.035$; placing sources at higher redshift raises the expected signal and so lowers $A$. A clustering-redshift calibration of the same bins with DESI finds shifts of $(+0.026,-0.005,-0.043,-0.050)$~\cite{ChoppindeJanvry2026HSC}, considerably smaller than the cosmic-shear posterior shifts in bins~3 and~4 of~\cite{Dalal2023}, and thus also consistent with $A=1$. The main-text results retain the released distributions without marginalizing over these shifts.

\FloatBarrier
\section{Velocity predictions and temperature correlations}
\label{sec:velocity-ksz-development}
\subsection{Velocity construction and mock checks}
\label{sec:native-shell-velocity}
We smooth and interpolate total-matter mass $M_j$ and physical outward radial momentum $P_j$ separately, then take their ratio:
\begin{equation}
 v_R(r,\hat{\boldsymbol n})=
 \frac{\sum_j w_j(r)[H_jP_j](\hat{\boldsymbol n})}
      {\sum_j w_j(r)[H_jM_j](\hat{\boldsymbol n})},
 \label{eq:native-shell-velocity}
\end{equation}
with radial and angular filters
\begin{equation*}
 \begin{aligned}
 w_j(r)&=e^{-(r-r_j)^2/(2R^2)}\,\mathbf 1_{|r-r_j|\leq4R},\\
 H_{j,\ell}&=\exp\!\left[-\frac{\ell(\ell+1)}{2}(R/r_j)^2\right].
 \end{aligned}
\end{equation*}
Here $r_j$ is the volume-weighted shell radius and $R=15\,h^{-1}\Mpc$. We use 92 consecutive shells of the 400-shell lightcone, $N_{\rm side}=256$ and three-iteration transforms, retaining monopoles. This filters radial velocity on a finite lightcone, rather than a Cartesian velocity field. The linear reference for mock validation uses homogeneous shell mass with the same modes and filters, omitting the second-order term $\delta_{\rm L}v_{\rm L}$.
Note, increasing $N_{\rm side}$ to 512 leaves the comparison in section~\ref{sec:mock-results} unchanged, checking projection rather than dynamical convergence.

\subsection{Galaxy sample and aperture temperatures}
\label{sec:r20-observed-temperature}
Both velocity methods use the same 825{,}580 released LRGs at $0.4\leq z\leq1.1$, positioned using catalogue redshifts and the DESI cosmology without a real-space correction. Galaxy centres lie within the ACT footprint. We use the available shells in equation~\eqref{eq:native-shell-velocity}, with a positive mass denominator for every galaxy, and impose no additional reconstruction-mask margin. The primary measurement uses the delivered temperatures throughout each aperture, including flagged pixels, without mask-based pixel exclusion or renormalization. Requiring unit footprint weight and zero inpaint and subtracted-source flags throughout every aperture leaves 795{,}726 galaxies and gives $S/N=10.51$ for resimulation.

The standard and tSZ-deprojected ACT+Planck DR6.02 NILC maps have 0.5-arcmin pixels and a 1.6-arcmin beam~\cite{Coulton2024}. Integration on the native plate carrée (CAR) grid includes pixel solid angles and fractional intersections. We report integrated CAP temperatures $d_{mp}(\alpha)=\Omega_\alpha T^{\rm CAP}_{mp}(\alpha)$ in $\mu\mathrm K\,\mathrm{arcmin}^2$ at nine equally spaced radii from 1 to 6 arcmin, with no additional harmonic filtering. We use uniform galaxy weights; velocity means and standard deviations are recomputed for each selected sample. Using catalogue \texttt{WEIGHT}, without FKP weighting, gives $S/N=9.36$ for resimulation and $9.47$ for conventional reconstruction. Centring removes the catalogue-mean aperture-temperature contribution.

Conventional reconstruction uses MultiGrid on DESI DR1 v1.2, including redshift-space distortions, $15\,h^{-1}\Mpc$ smoothing, $b=2$ and effective $z=0.78$~\cite{RiedGuachalla2025LRG}; physical velocities omit the additional line-of-sight symmetric-reconstruction (RecSym) displacement factor. Using eight random catalogues per cap gives $\mathcal A=0.642\pm0.062$ ($S/N=10.42$). As a check, substituting the released velocities\footnote{\url{https://doi.org/10.5281/zenodo.15081008}, \texttt{fig17\_vel\_dist.npz}.} gives $S/N=10.50$ with the same processing.

\subsection{Profile fitting and temperature covariance}
\label{sec:temperature-covariance}
We fit the nine integrated temperatures $\boldsymbol d$ to the fixed, released Illustris $z=0.5$ profile $\boldsymbol s$~\cite{RiedGuachalla2025LRG}:
\begin{equation}
 \widehat{\mathcal A}=\frac{\boldsymbol s^{\mathsf T}C^{-1}\boldsymbol d}{\boldsymbol s^{\mathsf T}C^{-1}\boldsymbol s},
 \qquad
 \sigma_{\mathcal A}=(\boldsymbol s^{\mathsf T}C^{-1}\boldsymbol s)^{-1/2},
 \qquad S/N=\widehat{\mathcal A}/\sigma_{\mathcal A}.
 \label{eq:ksz-profile-fit}
\end{equation}
The amplitude uses uncorrected velocity normalization and is not a gas-parameter measurement; a common multiplicative velocity-correlation correction would leave $S/N$ unchanged.

For the primary amplitude fit, we estimate the covariance $C$ of the velocity-weighted aperture-temperature profile from 10{,}000 galaxy-bootstrap resamples~\cite{Schaan2021CAP,RiedGuachalla2025LRG}, recomputing weighted velocity means and standard deviations. Shared draws preserve covariance across apertures, maps, velocity models and nested selections. Individual-galaxy resampling holds the sky fixed and does not fully capture spatial sky correlations. We also resample sky patches rather than individual galaxies, preserving correlations within each patch. Across the tested patch layouts, our standard-map profile gives $S/N=9.45$--$11.58$, compared with $10.44$ for the primary galaxy bootstrap. The standard-minus-tSZ-deprojected amplitude difference is $-0.050\pm0.117$, including shared covariance.

\FloatBarrier
\section{Survey windows and projection weights}
\label{sec:support-robustness}
We construct angular weights from four public DESI DR1 v1.2 LRG random catalogues per cap, with total surface density $\bar n_{\rm R}=4\times2{,}500\,\mathrm{deg}^{-2}$. At $N_{\rm side}=1{,}024$, let $N_{\rm R}(p)$ count randoms in pixel $p$ of area $\Omega_p$, and $U_{\rm DESI}(p)$ indicate whether the DESI reconstruction mask is nonzero anywhere along the radial interval. We use
\begin{equation}
 F(p)=\frac{N_{\rm R}(p)}{\bar n_{\rm R}\Omega_p}\,U_{\rm DESI}(p).
 \label{eq:random-angular-weight}
\end{equation}
This estimates fractional angular coverage, retaining $F>1$ fluctuations from finite counts. DESI and all mocks share these angular weights, while each keeps its own radial mask weights.

For CMB survey $s$, let $I_s$ be the binary intersection of $F>0$ with the release-valid footprint. The window is $W_s=F I_s(G_{0.5^\circ}*I_s)$: a Gaussian of $0.5^\circ$ full width at half maximum smooths the intersection through $\ell=2{,}000$, with the smoothed factor clipped to $[0,1]$. The binary factor keeps the window zero outside the footprint. Each map carries one window factor. SO uses its nominal MF footprint; HSC uses $F$ times catalogue weights and LSST uses $F$ times the planned Rubin footprint (appendix~\ref{sec:galaxy-calibration}).

Table~\ref{tab:wl-areas} reports catalogue area $A_{\rm cat}=N_{\rm R}(W>0)/\bar n_{\rm R}$ and effective area $A_{\rm eff}=\Omega_p(\sum_p W_p^2)^2/\sum_p W_p^4$, where $W_p$ is the analysis-window weight in pixel $p$ and $N_{\rm R}(W>0)$ counts random-catalogue objects in positive-weight pixels. The sums run over pixels. Doubling the random density and recomputing references and covariance changes the resimulation amplitudes for Planck, ACT and joint HSC by at most $0.15\sigma_A$ and $A/\sigma_A$ by at most $2.8$ per cent.

We also test the C1 and C2 edge-apodization profiles used by NaMaster,\footnote{\href{https://namaster.readthedocs.io/en/stable/api/pymaster.utils.html}{NaMaster apodization documentation}.} $f_{\rm C1}(x)=x-\sin(2\pi x)/(2\pi)$ and $f_{\rm C2}(x)=[1-\cos(\pi x)]/2$, applied as $W_s=F I_s f(x)$. Here $x$ is the chord distance to the nearest excluded pixel centre divided by the chord corresponding to $0.5^\circ$, capped at one, so both tapers reach full weight at $0.5^\circ$. Recomputing reference profiles and covariance gives compatible amplitudes ($A\simeq0.86$ for Planck and $0.99$ for ACT). They downweight more sky, reducing $S/N$ from $16.0$ to $13.4$--$13.6$ for Planck and from $19.3$ to $15.6$ for ACT; the low Planck amplitude persists.

We trilinearly interpolate the binary \LiFT{} mask~\cite{Parker2026} over the eight neighbouring grid nodes to obtain a fractional mask weight $w(\boldsymbol x)$ between zero and one. Radial projection integrates $w\delta$ with the lensing kernel, without an additional taper or rescaling to full coverage. Initial fields remain untapered; density contrasts use the cosmic mean and each shell's full volume.

We repeated the analysis using only cells fully covered in DESI and every mock, keeping angular windows, targets and scale cuts fixed and recomputing reference profiles and covariances. The fitted amplitudes changed by $-0.006$, $+0.024$ and $-0.001$ for Planck, ACT and joint HSC, respectively, or at most $0.5\sigma_A$.

\FloatBarrier
\section{Abacus tests}
\label{sec:abacus-tests}
\subsection{Sensitivity to the mock}
\label{sec:abacus-robustness}
\begin{figure}[!htbp]\centering
\includegraphics[width=\textwidth]{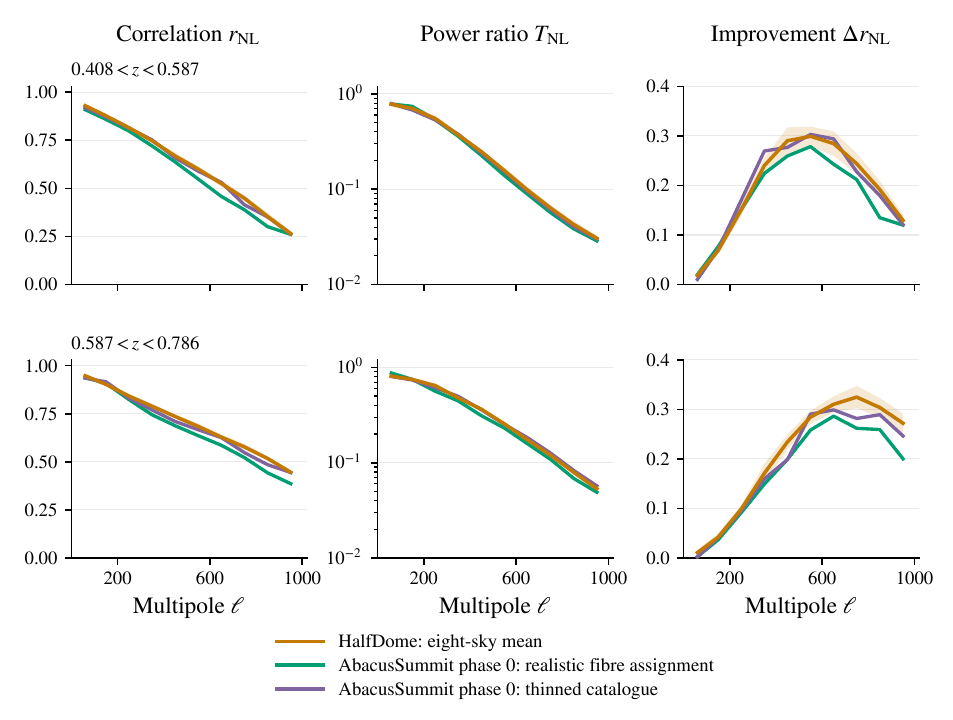}
\caption{\textbf{Projected matter in AbacusSummit phase~0 and HalfDome.} Rows show lower and middle redshift slabs on matched interior windows of $295$ and $449\,\mathrm{deg}^2$, respectively. Columns show nonlinear correlation, power ratio and the paired nonlinear correlation improvement against original simulation matter truth, in ten bands over $20\leq\ell\leq1{,}000$. The HalfDome curve and band give the eight-sky mean and sample standard deviation; improvement scatter uses differences within each sky. The two AbacusSummit curves show the realistic ALTMTL (labelled ``realistic fibre assignment'' in the legend) and thinned catalogues for phase~0, evolved in the AbacusSummit background, and carry no ensemble error band.}
\label{fig:abacus-halfdome-scales}
\end{figure}

To test how reconstruction accuracy depends on the mock, we compare the FastPM-evolved initial fields obtained by neural reconstructions on HalfDome to neural reconstruction on AbacusSummit \cite{Parker2026}. For AbacusSummit we consider both realistic ALTMTL and thinned catalogues. Figure~\ref{fig:abacus-halfdome-scales} shows two projected matter slabs with matched radial selection and angular processing. The projected comparisons use the original matter lightcone from AbacusSummit phase~0, restricting all compared fields to its available sky coverage. 
Correlations and gains are broadly similar to HalfDome. The realistic ALTMTL catalogue gives slightly lower high-multipole correlation and gain relative to the thinned catalogue.

\subsection{Sensitivity to the forward model}
\label{sec:abacus-forward-model}
\begin{figure}[p]
\centering
\includegraphics[width=.98\textwidth,height=.80\textheight,keepaspectratio]{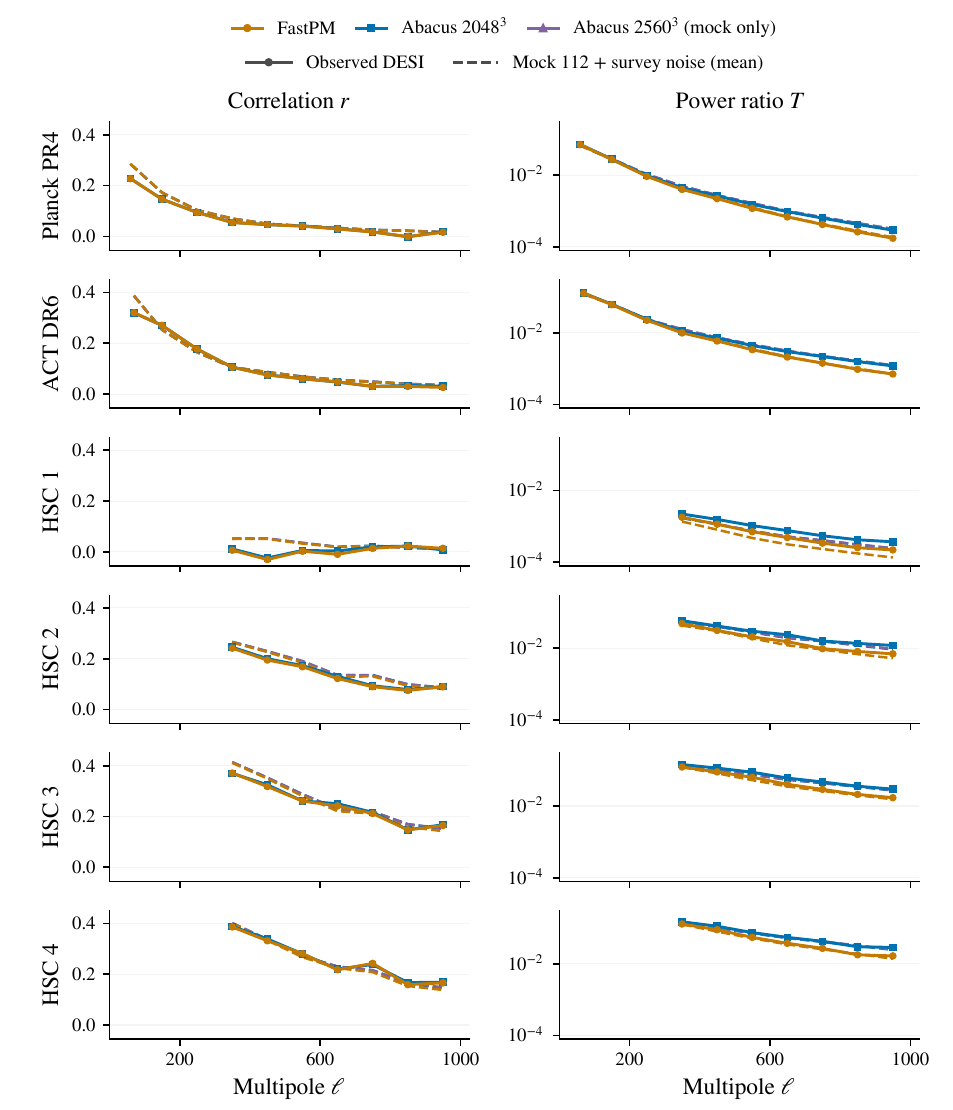}
\caption{\textbf{Lensing comparison of the nonlinear forward models.}
Rows show Planck PR4, ACT DR6 and HSC source bins 1--4. Columns show $r$ and $T$.
Orange, blue and purple distinguish FastPM, Abacus $2048^3$ and Abacus
$2560^3$ (for the HalfDome mock only). Solid curves with markers use DESI and the observed lensing maps. Dashed curves
show noise-averaged HalfDome mock~112 ratios using full-depth targets. Windows, multipole
bands, source calibration and lensing operators match the primary analysis.
The HSC rows retain $300\leq\ell\leq1000$ and use full-depth E-mode mock targets
with shared shape noise. 
Conditional-noise uncertainties are omitted for clarity.}
\label{fig:abacus-forward-model}
\end{figure}

We validate the adequacy of the adopted FastPM settings by evolving the same initial modes with Abacus~\cite{Garrison2021Abacus}. We do this for both the initial conditions inferred from HalfDome mock~112 and the DESI data. We use $2048^3$
particles for both, and additionally use $2560^3$ for mock~112 as a resolution test.
Figure~\ref{fig:abacus-forward-model} shows that Abacus yields more small-scale
power, while changes in correlation are negligible. This supports our present correlation-based conclusions.

Table~\ref{tab:abacus-forward-settings} gives the full Abacus settings. We zero-pad
the reconstructed $1024^3$ Fourier grid to the particle lattice without adding
modes, scale the $z=0$ field by $D(99)/D(0)$, and initialize with native 2LPT.
Particle linear theory corrections are disabled. The DESI and HalfDome
cosmologies are those specified in Section~\ref{sec:forward-evolution}.
Survey windows, radial projections, scale cuts and lensing operators match
the FastPM comparison. Abacus starts at $z=99$ and FastPM at $z=9$, so both
initialization and evolution settings enter the comparison. The two Abacus
resolutions share the same force and softening parameters and adaptive
timestepping criteria.

\begin{table}[htb]
\centering
\begin{tabular}{lc}
\toprule
Setting & Value \\
\midrule
Box side [$h^{-1}\Mpc$] & $5{,}333.33$ \\
Particle and native LPT lattice & $2048^3$; $2560^3$ for mock~112 only \\
Initial / final redshift & $99$ / $0.4$ \\
Force cells per side (\texttt{CPD}) & $495$ \\
Multipole order & $10$ \\
Near-field / derivative-expansion radius [cells] & $2$ / $8$ \\
Force softening & Single spline \\
Plummer-equivalent proper softening [$h^{-1}\mathrm{kpc}$] & $65.1042$ \\
Maximum comoving softening [$h^{-1}\mathrm{kpc}$] & $781.25$ \\
\texttt{TimeStepAccel} / \texttt{TimeStepDlna} & $0.25$ / $0.03$ \\
\bottomrule
\end{tabular}
\caption{Abacus forward-model settings. The comoving Plummer-equivalent
softening is $\min(65.1042/a,781.25)\,h^{-1}\mathrm{kpc}$, where $a$ is the
scale factor. \texttt{TimeStepAccel} controls the adaptive acceleration-based
step, and \texttt{TimeStepDlna} caps $\Delta\ln a$.}
\label{tab:abacus-forward-settings}
\end{table}

\FloatBarrier
\bibliographystyle{JHEP}
\bibliography{references}
\end{document}